# The fate of a grain boundary is governed by its network environment

V.S. Venkatesh[1], Y. Zhang[2,☨], W. Ludwig[3], P. Staublin[1], K. Thornton[1,4] and A.J. Shahani[1,☨]

1 Department of Materials Science and Engineering, University of Michigan, Ann Arbor, MI 48109, USA

2 Department of Civil and Mechanical Engineering, Technical University of Denmark, Lyngby, Denmark

3 ESRF - The European Synchrotron, Grenoble, 38043, France

4 Department of Nuclear Engineering & Radiological Sciences, University of Michigan, Ann Arbor, MI 48109, USA

☨ Corresponding authors, emails: shahani@umich.edu, yubz@dtu.dk

## Abstract

Polycrystalline materials derive many of their properties from networks of interacting grain boundaries that evolve during processing. Although models and theories of grain growth have advanced considerably, it remains difficult to determine which features of real grain-boundary networks control their evolution. Here we train a graph neural network with topology-aware physical constraints directly on four-dimensional (three-dimensional space- and time-resolved) synchrotron diffraction contrast x-ray tomography data comprising more than 20,000 tracked grain boundaries to predict whether individual boundaries persist, appear, or disappear upon annealing. The model correctly classifies over 84% of topological events and transfers successfully to new experimental conditions. Analysis of the trained model reveals that the fate of a boundary is governed by network environment rather than by boundary properties alone. Comparison with phase-field simulations further identifies which descriptors are missing from current grain-growth models, providing a roadmap for incorporating experimentally-observed network effects into predictive theories of microstructure evolution.

---

Microstructure plays a decisive role in determining the mechanical[1–4], thermal[5–7], and functional[8–11] properties of polycrystalline materials. Because grain size is one of the most influential microstructural features, understanding and controlling its evolution via grain growth has been a central objective in materials science for decades. Classical descriptions of grain growth are based on curvature-driven grain boundary (GB) migration, in which a boundary’s velocity is proportional to the product of its mobility and the capillary driving force, the latter arising from GB energy and curvature[12–14]. These models have yielded important analytical results, including the parabolic grain-growth law and topological relationships such as the von Neumann-Mullins relation, providing a useful framework for understanding (normal) grain-growth behavior.

Despite these successes, predicting the evolution of individual GBs in real polycrystalline materials remains challenging. Analytical theories rely on simplifying assumptions including isotropic GB properties, idealized geometries, and mean-field approximations. In contrast, real GB networks are heterogeneous and highly interconnected, with boundary energies and mobilities that depend on crystallographic character and interfacial chemistry[15,16]. The fate of any individual GB is therefore influenced not only by its own properties but also by the state of the surrounding network. These neighborhood effects are difficult to capture within classical theoretical frameworks and may contribute to longstanding discrepancies between model predictions and experimental observations, particularly in three dimensions (3D)[17,18].

A wide range of computational approaches, including Monte Carlo Potts models[19,20], phase-field methods[21–23], cellular automata[24,25], and front-tracking techniques[26] have been developed to address some of these limitations. Although these approaches have significantly advanced our understanding of grain growth, they necessarily incorporate simplifying assumptions that can limit quantitative agreement with experiments[27]. Recent experimental observations have further highlighted these shortcomings, showing that GB velocity can exhibit weak correlation with local curvature in some systems[17], suggesting that important aspects of GB network evolution remain unresolved.

Machine learning (ML) offers an alternative route to studying grain growth by learning directly from microstructure evolution data rather than from predefined physical relationships. Most ML approaches for microstructural evolution have been trained on synthetic data generated by simulations[28–30], which restricts them to the physics already present in the underlying model and limits their ability to identify discrepancies between simulations and experiments. At the same time, advances in x-ray diffraction contrast tomography (DCT) and high-energy diffraction microscopy (HEDM) now provide time-resolved 3D measurements of evolving polycrystalline microstructures[31–33], creating an opportunity to learn grain-growth behavior directly from experiments.

Graph neural networks[34,35] (GNNs) are especially well suited to this problem because polycrystalline microstructures can be represented naturally as graphs, with grains as nodes and GBs as edges. Unlike voxel-based approaches, graph-based representations scale with the number of grains and explicitly encode neighborhood connectivity, enabling quantification of the influence of the surrounding GB network on local boundary evolution.

In this work, we develop a topology-aware GNN framework trained directly on four-dimensional synchrotron DCT measurements of grain growth in polycrystalline iron (Fe). Unlike conventional graph-learning approaches, the framework uniquely incorporates topology-based physical constraints during training to encourage physically admissible GB network evolution. Using more than 20,000 experimentally observed GBs in Fe, the model predicts GB fate (appearance, disappearance, and persistence) across successive annealing intervals. We demonstrate that the GNN model achieves high predictive accuracy and generalizes across temperatures and timescales via transfer learning. More importantly, analysis of the learned representations reveals that GB fate is governed strongly by network environment rather than by boundary properties alone. By comparing models trained on experimental observations against simulations based on the Allen-Cahn equation with isotropic properties, we further identify descriptors that are captured by the grain-growth phase-field model and those that remain absent. These results establish machine learning on experimental data as a framework for uncovering governing mechanisms of GB network evolution and for diagnosing missing physics in microstructure evolution models.

## Results

We begin by summarizing the experimental data, sample preparation, and model architecture that form the basis of our analysis. Additional details are described in Methods.

### Experimental representation and learning framework

The dataset comprises DCT time-series reconstructions of pure Fe collected at $870\ °C$ with a $5$ min annealing interval. Four consecutive time steps were acquired under these conditions; additional datasets were also acquired at $870\ °C$ for $20$ min and $920\ °C$ for $5$ min and are included in subsequent analyses. The reconstructed microstructure at state 1 and the interior grains retained for analysis are shown in **Fig. 1**. Post-reconstruction data processing, including smoothing and tracking across time steps, is detailed in Methods, ‘Data collection and preprocessing.’

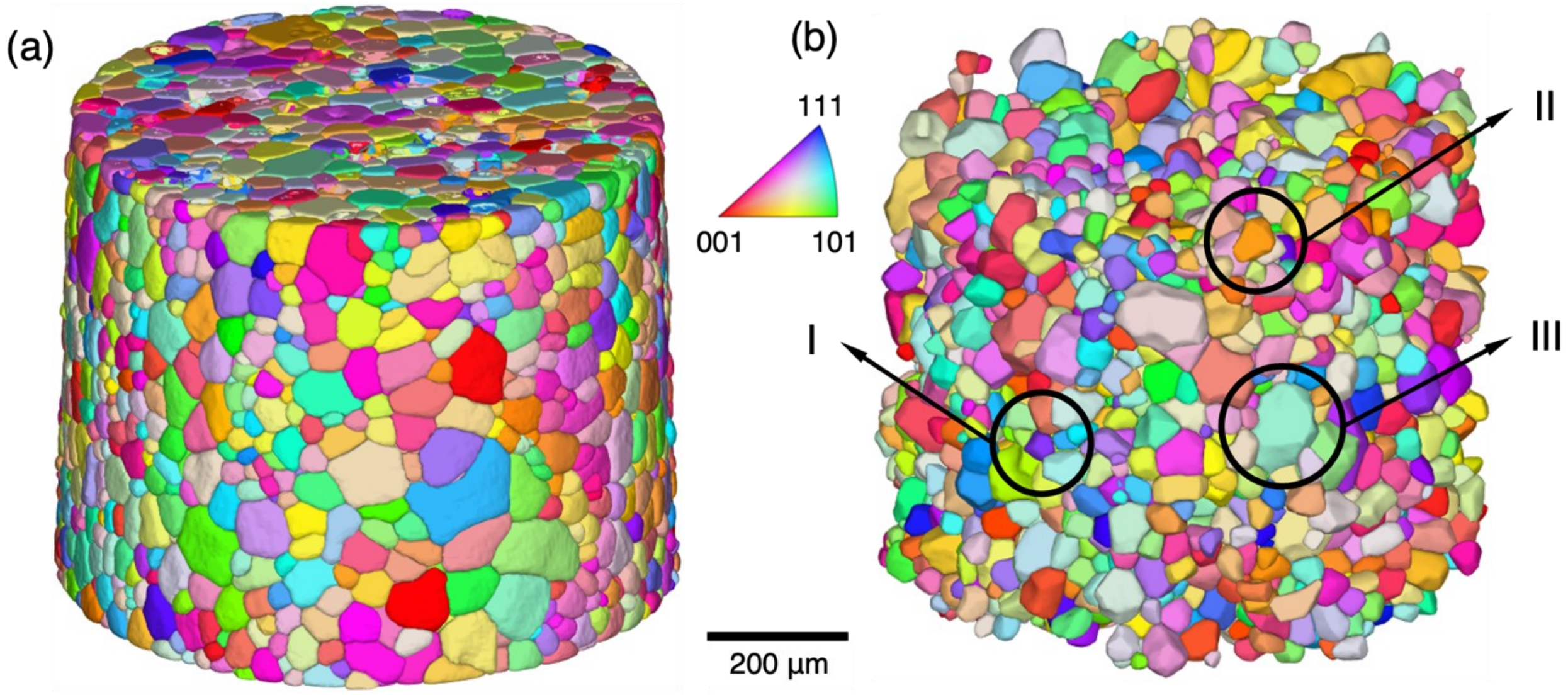

**Fig. 1.** Microstructure of the pure iron sample at state 1, following complete recrystallization. (a) Full 3D reconstruction, with grains colored by crystallographic orientation along the sample cylinder axis; see standard triangle. (b) Interior grains retained for analysis after removal of surface-touching grains. Three representative grains used for later analyses are highlighted: I (losing faces over time), II (retaining faces), and III (gaining faces).

We identified all interior GBs in the sample, defined as boundaries shared by two grains that do not intersect the sample surface. For each interior GB, we computed eight descriptors spanning crystallographic, topological, and geometric categories: (1) misorientation angle, (2) Coincident Site Lattice (CSL) flag, (3) triple-line count, (4) quadruple junction count, (5) Coxeter residual, (6) boundary area, (7) boundary perimeter, and (8) curvature spread (see Methods, ‘Feature extraction’). The CSL flag is a binary variable that identifies special boundaries associated with lower GB energy[36]. The Coxeter residual measures how far a boundary’s neighborhood departs from the topology expected of a space-filling grain network[37]. Curvature spread quantifies heterogeneity in surface curvature, predictive of localized migration behavior. The eight descriptors were selected from a candidate set of fifteen through statistical downselection[38]: first removing redundant features via correlation analysis, then retaining only those showing systematic differences across boundary event classes (appearance, persistence, disappearance). A comprehensive list of these features and their mathematical formulations is provided in **Supplementary Note 1 (Supplementary Table 1)** of the supplementary material.

When each parameter was considered individually, it could not determine GB fate (see **Supplementary Fig. 1**). Every feature separated the classes (boundary persistence, appearance, and disappearance) to some degree, but the distributions overlapped substantially. One trend is counterintuitive: low-misorientation boundaries disappear at an elevated rate, despite the expectation that low-energy, low-mobility boundaries persist during annealing. Several effects confound this. For example, low-misorientation boundaries are relatively rare (8.5% by number), tend toward small areas (4.6% by area), and small GB faces are eliminated preferentially in topological events regardless of character. Such entangled correlations indicate that GB fate could not be determined from any single descriptor and supported the use of a model that combined these features with the surrounding network context.

We represent the microstructure as an undirected graph $G = (V, E)$, where nodes $i \in V$ correspond to grains and edges $(i, j) \in E$ connect grain pairs sharing a boundary. All physical information is encoded on edges: each edge $(i, j)$ carries a feature vector $\mathbf{e}_{ij} \in \mathbb{R}^8$ constructed from the eight descriptors. Additional details on the graph formulation and feature extraction are given in Methods, ‘Feature extraction.’ We assigned each GB a class label based on its status across consecutive time steps: $y_{ij} = 0$ (persistence, present at both time step $t$ and $t + 1$), $y_{ij} = 1$ (appearance, absent at time step $t$ but present at time step $t + 1$), and $y_{ij} = 2$ (disappearance, present at $t$ but absent at $t + 1$). This yields approximately 46,000 labeled datapoints. The labeled data points were split into training (70%), validation (15%), and testing (15%) data sets. **Fig. 2** shows the trajectory of a single interior grain from step $t$ = 1 to 4 in real space, alongside its graph representation, with edges colored to indicate formation or disappearance events.

Each datapoint represents a single boundary along with its neighborhood graph. We define a neighborhood by graph distance: a $k$-hop neighborhood includes all boundaries within $k$ steps along the grain network from the target boundary. That is, a $0$-hop neighborhood consists of all boundaries directly connected to the target boundary (those sharing a grain with the target boundary); a $1$-hop neighborhood adds boundaries one step further, and so forth. We construct 3-hop neighborhoods for model input (Methods, ‘Graph Neural Network framework’).

We employ a message-passing graph neural network (GNN) architecture to predict GB fate from this graph representation, inspired by Ref. [39]. The key design element is the use of pairwise message passing, such that graph nodes iteratively update their representations by exchanging information with their neighbors. While message-passing GNNs have been applied to materials problems (e.g., Refs. [40–42]), our model operates directly on *edge features* by updating the message-passing scheme to aggregate edge information onto nodes and then propagate that information back onto edges. The model is trained with a multi-objective loss function ($\mathcal{L}$) combining a weighted cross-entropy term ($\mathcal{L}_{\mathrm{wCCE}}$) to account for class imbalance, a Coxeter consistency penalty ($\mathcal{L}_{\mathrm{Cox}}$), and a support-validity penalty ($\mathcal{L}_{\mathrm{SV}}$). The Coxeter consistency penalty penalizes deviations from the Coxeter relationship, a topological law for space-filling polyhedra relating the mean number of faces per grain to the mean number of edges per face (face sidedness)[37]. The support-validity penalty penalizes the appearance predictions ($y_{ij} = 1$) on GBs that already exist as well as the disappearance predictions ($y_{ij} = 2$) on GBs that do not currently exist in the dataset. Full details on the architecture, training procedure, and loss function formulation are provided in Methods, ‘Graph Neural Network framework.’

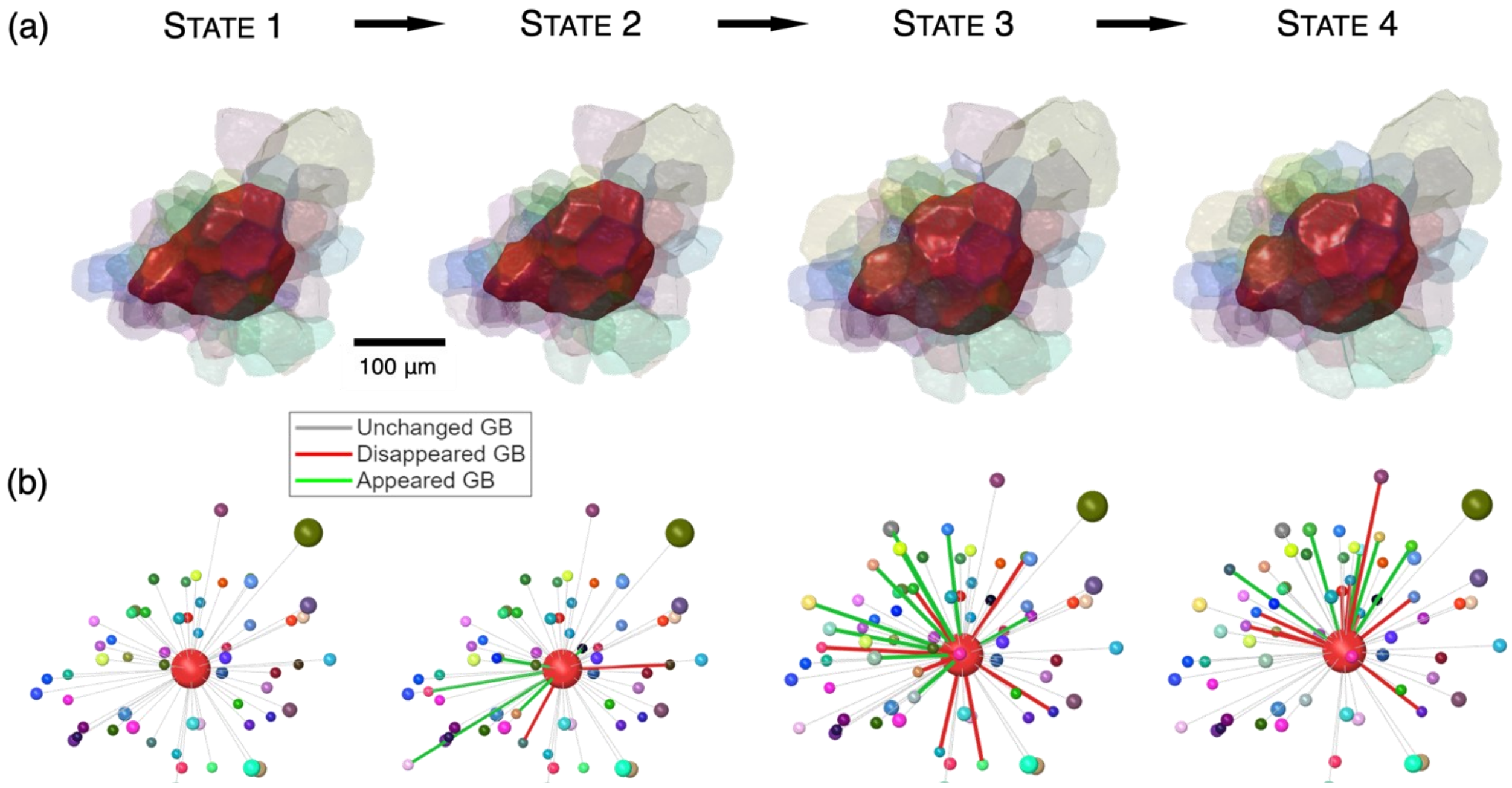

**Fig. 2.** (a) Sequential 3D rendering of a central grain (red) and its neighbors across the four time steps. (b) Graph representation of the GB network, where the central red node corresponds to the red grain from (a) and colored edges denote appearing (green), disappearing (red), and unchanged (gray) GBs.

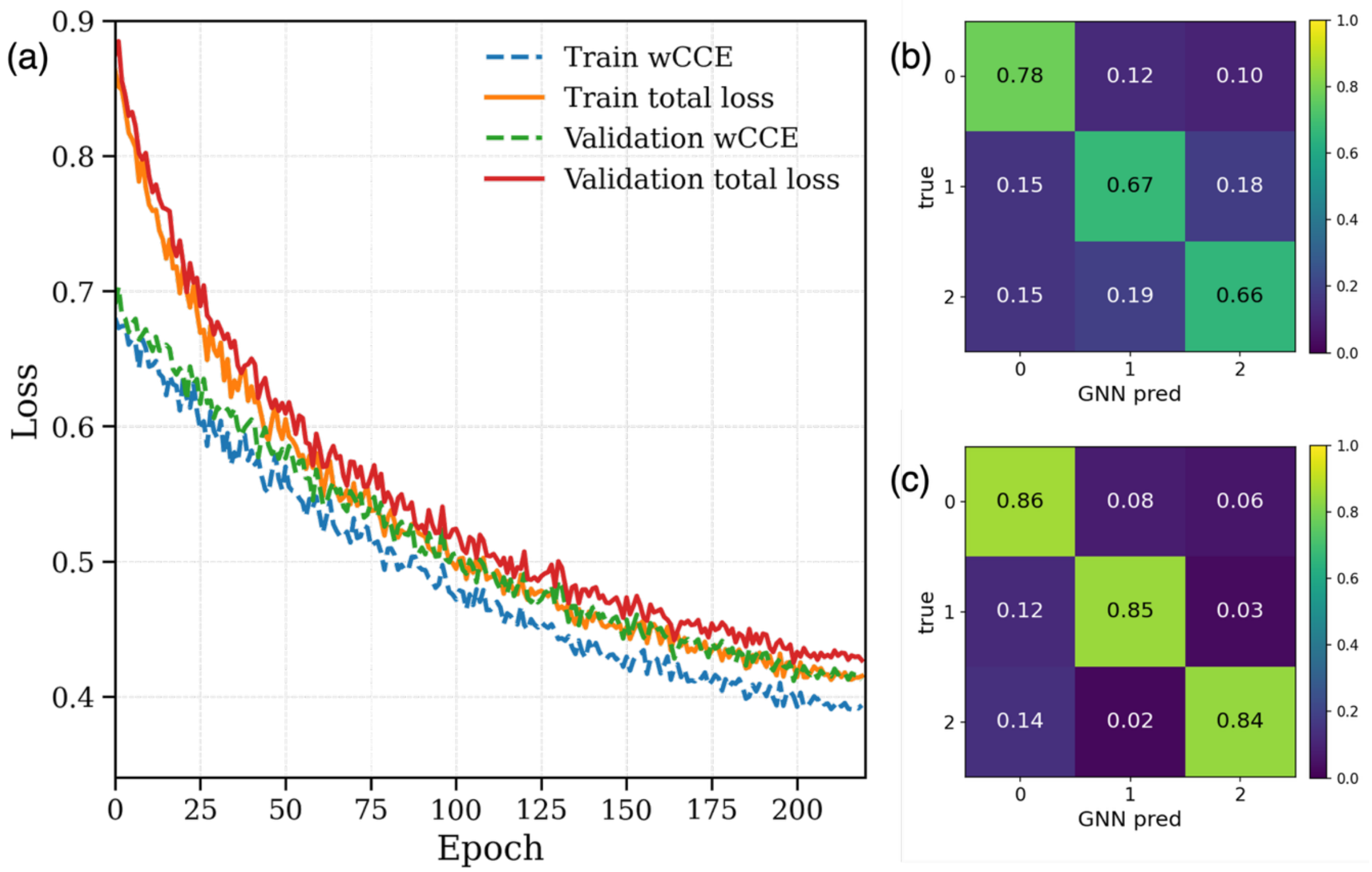

**Fig. 3.** (a) Training and validation loss curves over 220 epochs, showing the weighted categorical cross-entropy term $\mathcal{L}_{wCCE}$ and the total loss $\mathcal{L}$ for both training and validation datasets. Both losses decrease steadily without divergence, and the total loss converges toward $\mathcal{L}_{wCCE}$. (b, c) Normalized confusion matrices on the held-out test set, with predicted labels on the horizontal axis and experimental labels on the vertical axis, for GNNs trained using (b) only $\mathcal{L}_{wCCE}$ and (c) the total loss, $\mathcal{L}$.

Training and validation loss curves for both the weighted cross-entropy component $\mathcal{L}_{\mathrm{wCCE}}$ and the total loss $\mathcal{L}$ are shown in **Fig. 3(a)**. Both decrease steadily over approximately 220 training epochs without divergence. As training progresses, the total loss converges toward $\mathcal{L}_{\mathrm{wCCE}}$, indicating that the topology-aware loss terms $\mathcal{L}_{\mathrm{Cox}}$ and $\mathcal{L}_{\mathrm{SV}}$ diminish as the model learns to predict physically valid GB networks without requiring explicit regularization. The small gap between training and validation losses suggests good generalization to the validation dataset.

## Prediction of grain-boundary fate

With the standard model trained with unweighted categorical cross-entropy, $\mathcal{L}_{\mathrm{CCE}}$, we achieved true positive rates (as defined in Supplementary Note 2) ranging from $0.56$ to $0.74$; see **Supplementary Fig. 2**. Because persistence ($y_{ij} = 0$) dominated the training set, this model over-predicted the majority class and systematically suppressed the two minority event classes. Replacing $\mathcal{L}_{\mathrm{CCE}}$ with weighted categorical cross-entropy, $\mathcal{L}_{\mathrm{wCCE}}$ (**Fig. 3(b)**), raised the true positive rates to $0.78$, $0.67$, and $0.66$ for persistence ($y_{ij} = 0$), appearance ($y_{ij} = 1$), and disappearance ($y_{ij} = 2$), respectively. The minority classes were no longer suppressed relative to persistence, which indicated that class weighting mitigated the imbalance.

To isolate the role of each topology-aware term, we trained two additional models by adding each penalty separately to $\mathcal{L}_{\text{wCCE}}$. With the support-validity penalty $\mathcal{L}_{\text{SV}}$ (**Supplementary Fig. 3(a)**), the true positive rates were 0.79, 0.81, and 0.81 for persistence, appearance, and disappearance respectively. Confusion between appearance and disappearance nearly vanished (0.03 and 0.02), since $\mathcal{L}_{\text{SV}}$ strongly penalized structurally impossible predictions such as appearance on an existing edge. The remaining errors were events misclassified as persistence. With the Coxeter penalty $\mathcal{L}_{\text{Cox}}$ (**Supplementary Fig. 3(b)**), the true positive rates for persistence reached 0.84. However, those of appearance and disappearance dropped to 0.72 and 0.70, and 0.15 and 0.16 of these events were confused with each other. Because the Coxeter term constrained network topology globally rather than the behavior of individual boundaries, it shifted all boundary predictions in the same direction: when the predicted mean number of faces per grain was lower than the value expected from the Coxeter relation, the penalty favored appearance across the network, and when it was higher, the penalty favored disappearance. It therefore did not by itself improve the accuracy for distinguishing the two event classes.

The full multi-objective loss, $\mathcal{L} = \mathcal{L}_{\text{wCCE}} + \lambda_1 \mathcal{L}_{\text{Cox}} + \lambda_2 \mathcal{L}_{\text{SV}}$ (**Fig. 3(c)**), combined these effects. True positive rates increased to 0.86, 0.85, and 0.84, and off-diagonal terms were substantially suppressed relative to $\mathcal{L}_{\text{wCCE}}$ alone. When paired with $\mathcal{L}_{\text{SV}}$, which harshly penalized misclassified topological changes, the system-level constraint from $\mathcal{L}_{\text{Cox}}$ improved the model. Per-class true positive rates, precision, and macro-F1(the average F1 score across each class, where F1 is the harmonic mean of precision and true positive rates) for all loss configurations are summarized in **Supplementary Table 2**. The full loss, which combines both penalties, gives the most balanced performance across the three classes. Neither penalty reaches this balance on its own.

To understand which microstructural descriptors govern these predictions, we examine two complementary model-interpretability analyses: gradient-based saliency and permutation-feature-importance scores (**Supplementary Note 3**). Gradient-based saliency identifies input features to which individual predictions are most sensitive, revealing which descriptors exert the strongest local influence on the model's decision for a single boundary. Permutation feature importance quantifies the global decrease in model performance when a single feature's values are randomly shuffled across the full dataset, measuring how much the model relies on each descriptor for overall predictive accuracy. The gradient-based saliency in **Fig. 4(a)** reveals physically interpretable patterns. GB area (denoted “gb_area”) carries a large positive weight for persistence ($y_{ij} = 0$) and a negative weight for disappearance ($y_{ij} = 2$), consistent with the preferential elimination of small GBs during grain growth. The CSL flag (“csl_flag”) carries a large positive weight for persistence and a negative weight for disappearance, consistent with reduced mobility reported for certain CSL boundaries[43]. Similarly, the Coxeter residual (“cox_residual”) contributes with opposite sign to appearance and disappearance, indicating a tendency for local topological deviations from space-filling configuration to be resolved through GB formation or elimination. Curvature spread (“curv_spread”) shows a positive weight for disappearance, suggesting that boundaries with spatially heterogeneous curvature are more likely to be eliminated, even when their mean curvature is moderate.

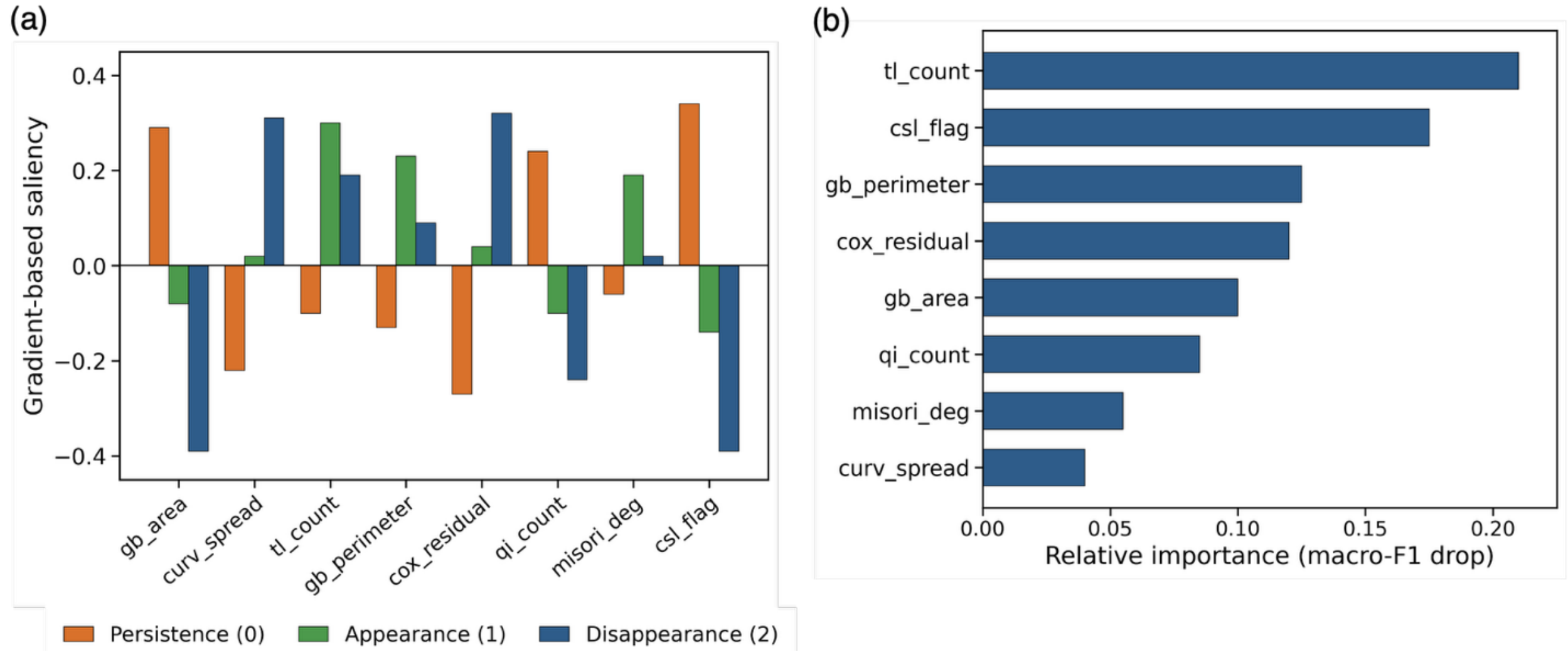

**Fig. 4.** Feature importance analysis for the three GB event classes. (a) Gradient-based saliency for the eight retained GB descriptors, showing the sign and magnitude of each feature's contribution to persistence (orange), appearance (green), and disappearance (blue) predictions. Positive sign indicates that higher feature values increase the predicted probability for that event class, while negative indicates the opposite. (b) Permutation feature importance, ranked by the drop in macro-F1 score when each feature is shuffled, aggregated across all three classes.

Permutation importance analysis in **Fig. 4(b)** provides a complementary, global assessment of feature importance that can diverge from the local sensitivity patterns revealed by saliency. Triple-line count (“tl_count”) emerges as the single most influential feature overall, followed by CSL flag, GB perimeter (“gb_perimeter”), Coxeter residual, GB area, quadruple junction count (“qi_count”), and misorientation angle (“misori_deg”). Curvature spread ranks last among the retained features despite its traditional association with curvature-driven grain growth. The dominance of topological and crystallographic descriptors over purely geometric ones suggests that GB fate is governed strongly by local network connectivity and crystallographic character, rather than by local boundary shape alone. These results indicate that the information controlling GB survival is encoded not only in the boundary itself but also in its position within the surrounding GB network.

## The role of network environment

To directly test the hypothesis that network context governs GB fate, we examined the effect of progressively increasing the neighborhood information available to the model. In all preceding analyses, the model operated on a 3-hop neighborhood (each node's representation is informed by nodes up to three edges away). To isolate the importance of neighborhood context, we systematically limited the input data available to the model, constraining it to 1-hop, 2-hop, and full 3-hop neighborhoods and measuring the resulting changes in prediction accuracy. **Fig. 5** shows the prediction performance obtained using subgraphs spanning 1, 2, and 3 hops from the candidate GB edge. Model performance improves systematically (with macro-averaged true positive rates increasing from $0.72$ to $0.78$ to $0.85$) with increasing neighborhood size, demonstrating that information beyond the boundary itself contributes substantially to predictive accuracy. This result provides direct evidence that GB evolution is influenced by network environment and motivates the use of graph-based representations capable of incorporating neighborhood information.

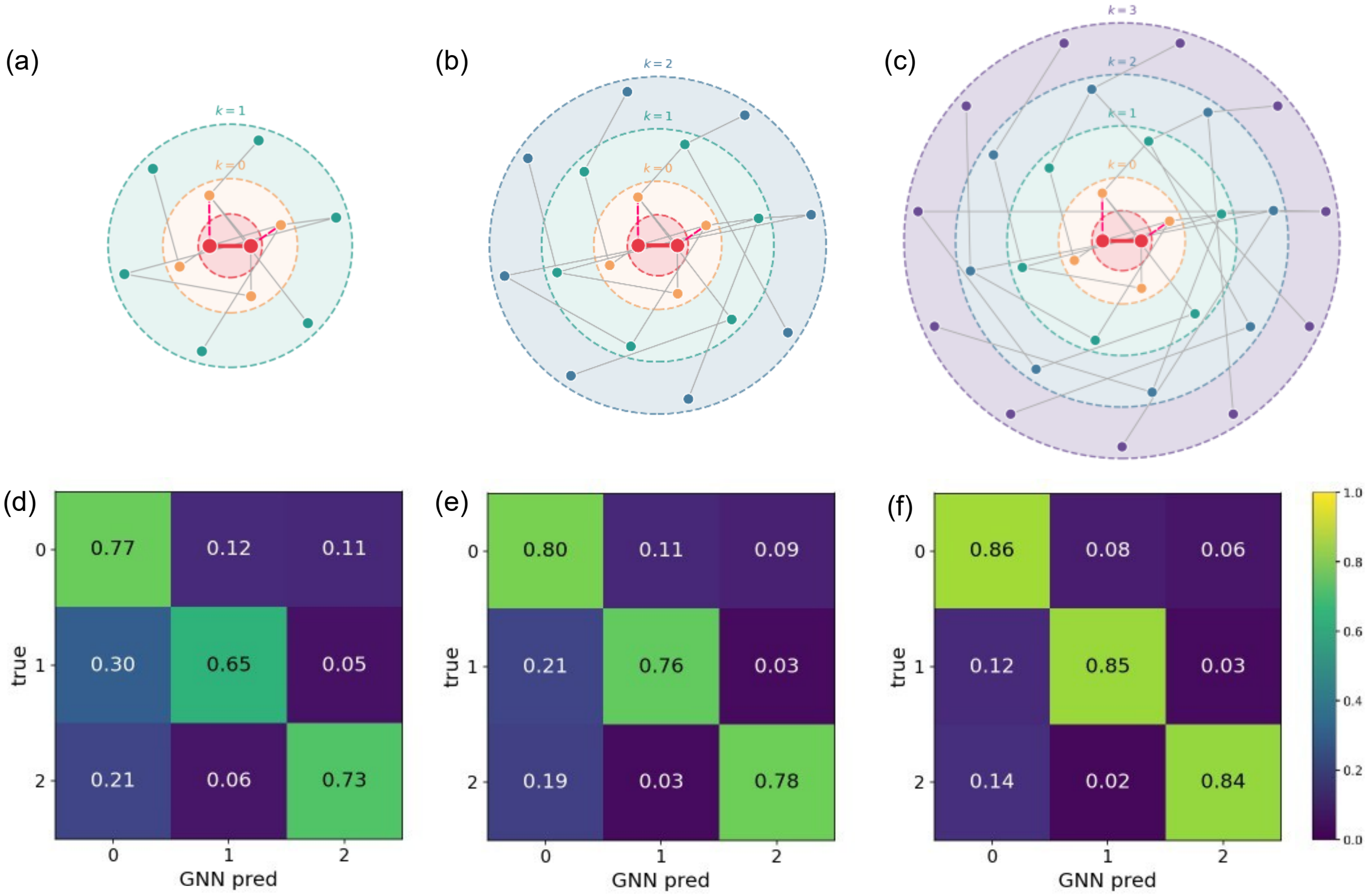

**Fig. 5.** Effect of neighborhood size on classification performance of the GNN model. (a–c) Schematic $k$-hop subgraphs centered on a target GB (red), shown for maximum hop radius $k = 1$, $k = 2$, and $k = 3$. (d–f) Corresponding confusion matrices of GNN prediction versus true GB class (from the experiment) for the models trained with $k = 1$, $k = 2$, and $k = 3$ neighborhoods, respectively.

To further isolate the role of network environment, we examine three representative grains shown in **Fig. 6(a)**: one gaining faces, one losing faces, and one remaining topologically stable (these are the same three grains identified in **Fig. 1(b)**). For each grain, we compute permutation feature importances for its constituent boundaries and compare against the ensemble feature importances computed across all grains in the gaining-, losing-, and retaining-faces categories. The results, shown in **Fig. 6(b)**, reveal differences between single-grain and ensemble importance rankings across all three grain categories. The consistent divergence between single-grain and ensemble importance rankings (irrespective of grain type) demonstrates that neighborhood topology carries predictive information beyond what is captured by local GB descriptors. This reveals a fundamental constraint: the fate of a GB cannot be predicted in isolation but only within the context of the polycrystalline network in which it resides. Network-level topology and connectivity encode information necessary for accurate prediction that is absent from boundary-level properties alone.

## Spatial extent of network effects

To determine the extent of information propagation on the network, we analyzed the spatial correlation of boundary events as a function of graph distance. For each boundary event (i.e., appearance or disappearance of a GB), we computed the conditional probability that a GB within $k$ hops of a changed edge also changes, for $k \in \{0,1,2,3,4,5,6\}$, where $k = 0$ denotes edges directly adjoining the changed edge as defined above. GBs within $k = 0$ hops of a vanishing boundary have a probability of vanishing of nearly 20%, compared to a dataset baseline of 8.2% (see Supplementary Note 4). Formation events show a similar (elevated) probability of approximately $17.5\%$ at $k = 0$ hops, decaying to the $7.1\%$ baseline by $k = 3$ hops. For a different dataset from the same sample collected at $870$ °C with a longer $20$ min annealing interval, the correlation extends further: vanishing events peak at $18\%$ and formation at $12\%$ at $k = 0$, with both remaining above baseline ($14.5\%$ and $9.2\%$ respectively) through $k = 4$ hops (**Supplementary Fig. 4(b)**). The extended spatial correlation in the prolonged anneal reflects how network information propagates during grain growth: when a boundary moves, it displaces connected triple junctions (TJs) and quadruple junctions, which influence neighboring boundaries, their junctions, and progressively more distant topological neighbors. The longer the time interval between consecutive scans, the further this cascade of interactions extends through the junction network, further supporting the findings that GB fate is an emergent property of the local network environment rather than a consequence of any single boundary attribute alone. The governing information is distributed across the GB network and can only be captured through models that explicitly account for the neighborhood environment.

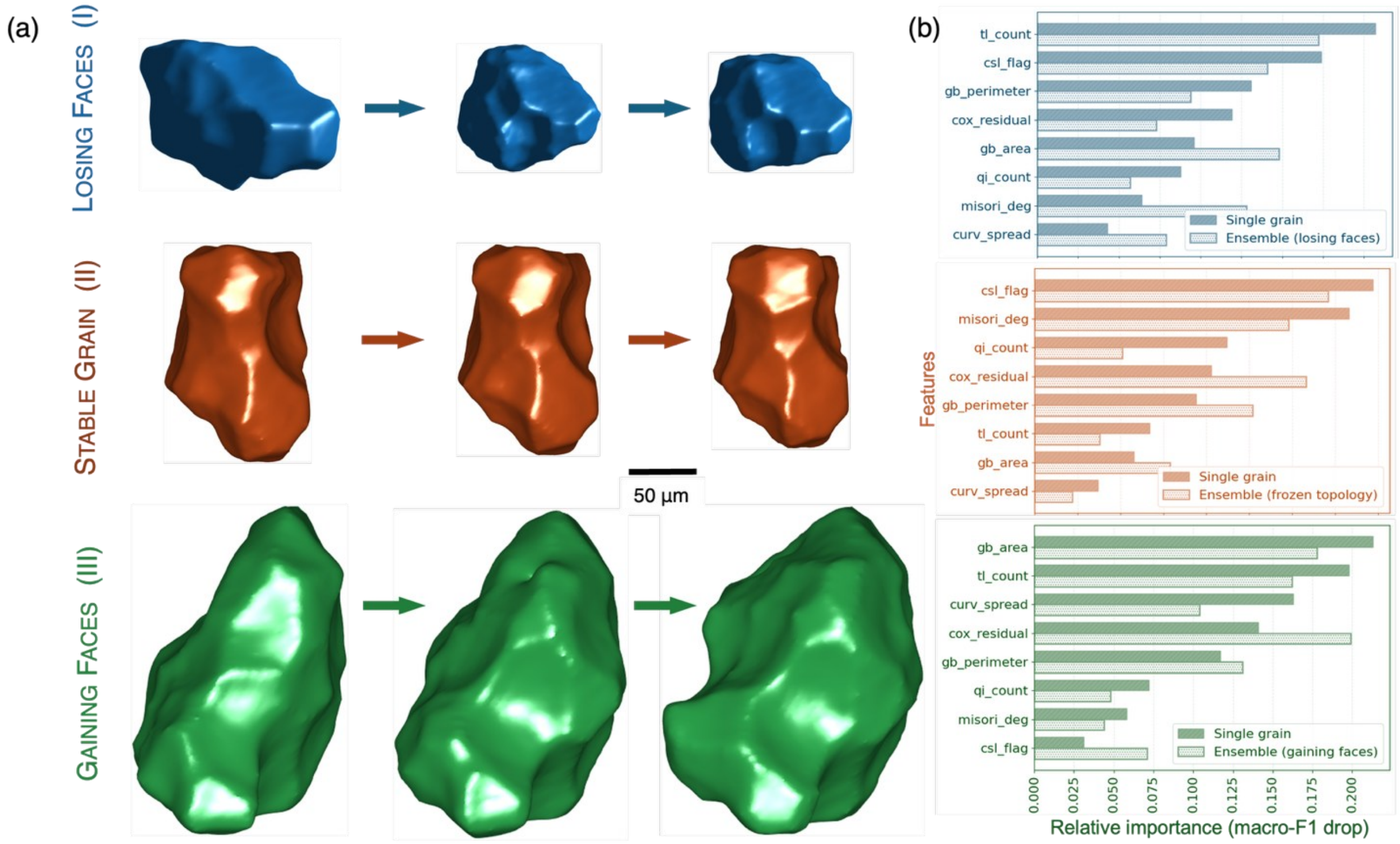

**Fig. 6.** (a) Evolution of representative grains that lose faces (I, blue), retain faces (II, orange), and gain faces (III, green) across states 1–3. (b) Permutation feature importances computed for the constituent boundaries of each individual grain (solid bars), along with the ensemble importance across all grains in the corresponding topological category (dotted bars). Note that the features are ordered in decreasing importance for each of the grains.

Part of the correlation in **Supplementary Figs. 4(a–b)** was trivial. When a grain shrank and vanished, all of its boundaries disappeared within the same interval. Because these boundaries shared TJs with one another, they were directly adjoining or close neighbors on the network, so each registered as a vanishing event near another vanishing event. This inflated the measured correlation without reflecting any interaction between distinct boundaries. To remove this contribution, we excluded every GB event lying within one hop of a vanished grain and recomputed these statistics; the results are presented in **Supplementary Figs. 4(c–d)** for the $5$ min and $20$ min annealed samples, respectively. The correlations persist: for the $5$ min anneal, the probability of vanishing near a vanished boundary was approximately $8.3\%$ and that of forming near a formed boundary was approximately $9.2\%$ at $0$ hops, and both decayed to approximately 3% by 3 hops. For the 20 min anneal, these probabilities were 8.7% and 14.6% at 0 hops, and decayed to approximately 2.2% and 6.3%, respectively, by 2 hops. Because 581 grains vanish over the longer anneal and all their incident boundaries are removed, far fewer GBs remain in the analysis for **Supplementary Fig. 4(d)**: only 2,635 of the original 18,691 state-1 boundaries survive the one-hop exclusion. These values, therefore, carry larger statistical uncertainty.

To further examine how the predictive contribution of each feature evolves with topological distance from the candidate GB, we computed permutation importance separately for boundaries at each hop order, $k = 0$ through $k = 3$. The feature hierarchies reveal a systematic shift in the information governing grain behavior as neighborhood distance increases, as shown in **Supplementary Fig. 5**. This contrasts with classical grain growth theory, which attributes boundary evolution primarily to local properties[12–14]. For grains that gain faces, geometric descriptors dominate locally, with curvature spread and GB area exhibiting the highest importance at $k = 0$. At larger distances of $k = 2$ and $k = 3$, however, the Coxeter residual becomes increasingly important, suggesting that grain growth is influenced by topological (dis-)equilibrium (i.e., boundaries with more or fewer edges than the Coxeter relation predicts for their adjoining grains) distributed across the broader network rather than by local boundary geometry. A grain gains faces not simply because of the area and curvature spread of its own boundaries, but because the surrounding network is in a state of topological imbalance that resolves in its growth. Conversely, grains losing faces are governed primarily by triple-line count and CSL flag near the GB ($k = 0$ and $k = 1$), while crystallographic descriptors gain importance at larger hop distances ($k = 2$ and $k = 3$). Finally, stable grains exhibit comparatively little variation with topological distance, with CSL character and misorientation remaining dominant across all neighborhood orders.

Taken together, these results indicate that the information governing GB evolution is hierarchically organized. Geometric and connectivity features dominate locally, while crystallographic and topological measures become increasingly important at larger distances. The ability to capture this hierarchy is a consequence of graph-based neighborhood aggregation and provides a mechanistic interpretation for the strong dependence of GB fate on network environment.

## Transfer learning across experimental conditions

This hierarchical organization suggests that learned representations should transfer across experimental conditions, including different annealing temperatures and intervals. We evaluated the efficacy of transfer learning using two target datasets collected under conditions distinct from the source datasets (as described above): one acquired at 870 °C with a 20 min annealing interval (representing a larger time interval, $\Delta t$, relative to the original dataset), and one at 920 °C with a 5 min interval (representing a higher temperature). Each of these conditions provided only a single anneal interval, yielding inadequate data to train a separate model from scratch.

The effect of transfer learning is shown in **Supplementary Fig. 6**, which reports normalized confusion matrices for both target datasets before and after fine-tuning of the final classification head (**Supplementary Note 5**). Without transfer learning, performance degrades substantially relative to the source dataset. At 870 °C with a 20 min interval, true positive rates fall to 0.55, 0.50, and 0.47 for persistence, appearance, and disappearance events respectively, with substantial off-diagonal confusion. At 920 °C with a 5 min interval, true positive rates improve modestly to 0.64, 0.60, and 0.58, but significant confusion between event classes remains. This degradation is consistent with a feature distribution shift between source and target conditions.

Fine-tuning the classification head substantially improves performance across all event classes. At 870 °C with a 20 min. interval, true positive rates increase to 0.78, 0.75, and 0.71 for persistence, appearance, and disappearance, respectively. At 920 °C with a 5 min. interval, true positive rates reach 0.82, 0.80, and 0.77. The improvement across both datasets indicates that the frozen backbone retains transferable representations of GB-network evolution, while the classification head adapts condition-specific event statistics.

## Identifying missing physics in phase-field models

The transferability of the learned representations raises a broader question: can they be used to diagnose discrepancies between experiments and physics-based simulations? To address this question, isotropic capillary-driven phase-field (PF) simulations of grain growth were initialized from the experimentally measured 3D grain structure at the first annealing state and evolved forward in time until the simulated GB surface area per unit volume matched that of the corresponding experimental states; see **Supplementary Note 6** for details. This procedure enables direct comparison of the resulting GB topological evolution. The trajectory of the grain presented in **Fig. 2(a)** is visualized again for the PF simulation; see **Fig. 7(a)**. The parameters used in the simulation are listed in **Supplementary Table 3**.

The simulated and experimental microstructures were compared at successive annealing intervals by evaluating whether individual GBs persisted, appeared, or disappeared between states. Normalized confusion matrices for transitions of states $1 \rightarrow 2$, $2 \rightarrow 3$, and $3 \rightarrow 4$ are shown in **Fig. 7(b-d)**. Across all transitions, persistence events are reproduced reasonably well, with true positive rates ranging from $0.67$ to $0.81$. In contrast, appearance events exhibit substantially lower true positive rates, reaching only $0.52$ to $0.68$ depending on the transition, suggesting that the PF model captures many aspects of GB elimination but struggles to reproduce the mechanisms responsible for the formation of new GBs.

To identify the origin of these discrepancies, we retrained the model using PF-predicted boundary events (as ground truth), while retaining the same eight-descriptor feature set, now extracted from the simulated microstructures. Crystallographic information was assigned to PF boundaries by tracking correspondence between experimental and simulated grain maps. The resulting model converged successfully

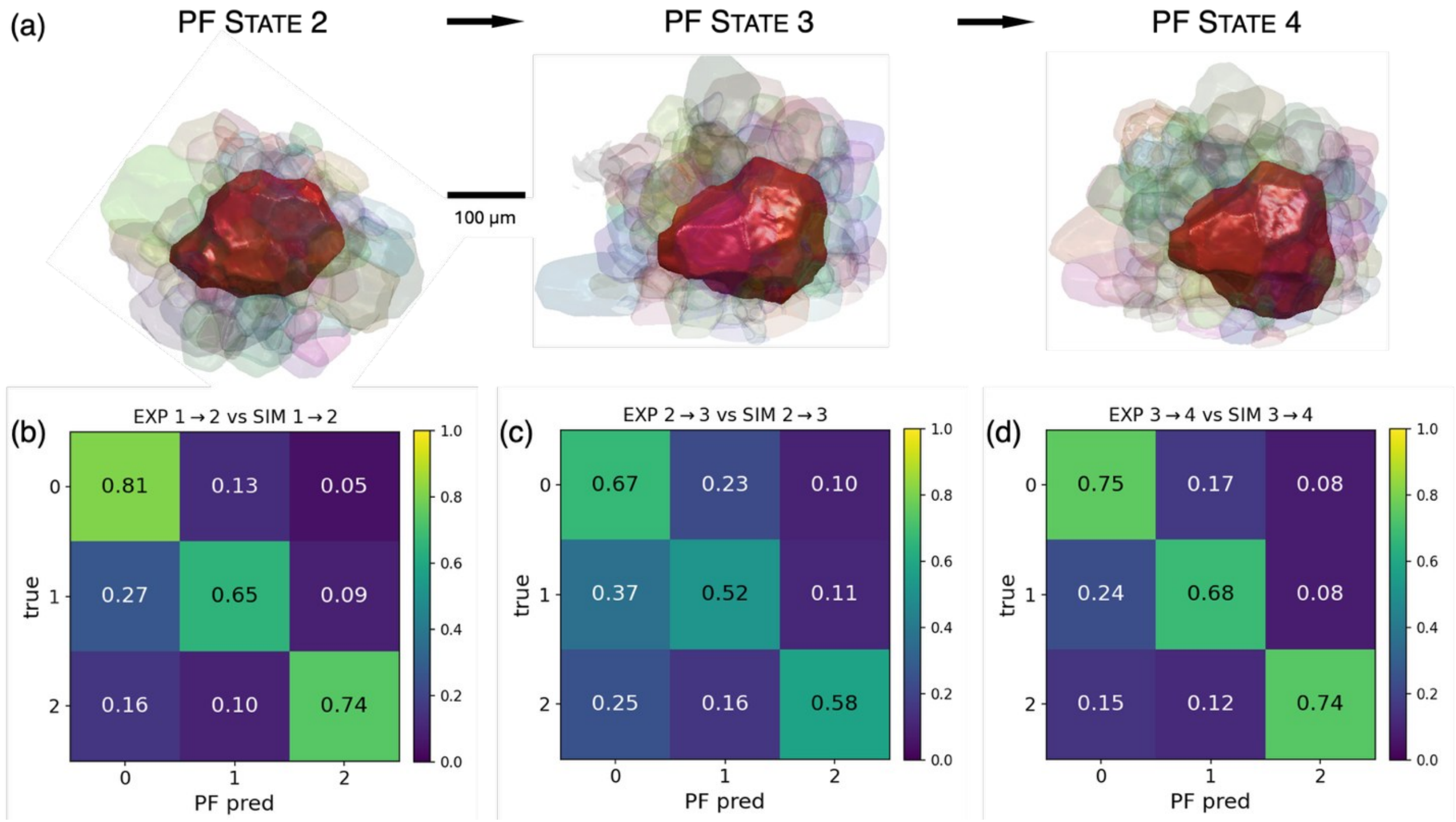

**Fig. 7.** (a) 3D rendering of the central grain (red) and its neighbors across three PF simulation states; the experimental trajectory of the same grain is depicted in Fig. 2(a). (b–d) Confusion matrices comparing PF predicted GB classes to experimental ground truth across consecutive state transitions: (b) $1 \rightarrow 2$, (c) $2 \rightarrow 3$, and (d) $3 \rightarrow 4$.

(**Supplementary Fig. 7**), achieving true positive rates of $0.94$, $0.85$, and $0.91$ for persistence, appearance, and disappearance, respectively, indicating that the PF dataset contains strong and internally consistent predictive information. The learned feature importances, however, differ markedly from those obtained using experimental ground truth (**Fig. 4**). As expected from the isotropic PF formulation, curvature spread and GB perimeter dominate predictions across all classes, whereas CSL flag and misorientation angle contribute little. Indeed, crystallographic and topological descriptors carry little weight because they are not coupled to GB kinetics in the PF simulation.

## Discussion

Techniques such as DCT now routinely produce 4D datasets tracking thousands of grains through successive annealing states. Acquiring these data is no longer the limiting step; rather, interpreting them is. Sampling the 4D space adequately and drawing meaningful conclusions about microstructure evolution require both large volumes of data and the infrastructure to interpret them, and no prescriptive model currently describes grain growth dynamics well enough to serve as that interpretive frame. The results presented here demonstrate that GNNs trained directly on experimental microstructure evolution data can serve not only as predictive models but also as tools for interrogating the physical mechanisms governing grain growth. The use of experimental rather than synthetic training data is a deliberate departure from most existing ML approaches to grain growth[41,44], and the results show it is both feasible and informative. Importantly, the differences between single-grain and neighborhood-based analyses (**Figs. 5–6**) showed that the information controlling boundary survival is encoded not only in the boundary itself but also in its position within the surrounding GB network, supporting the conclusion that GB fate is governed by network environment. This is most evident for appearance events, where the boundary does not yet exist and therefore carries no edge feature vector of its own, so the prediction is made entirely from the surrounding network context. These collective network effects are inaccessible to mean-field descriptions of microstructure based solely on local geometry or crystallography.

The successful transfer of the learned representations across temperatures and annealing intervals (**Supplementary Fig. 6**) further suggests that the model captures aspects of grain-growth physics that are not specific to a single experimental condition. The higher post-transfer performance at $920\ °C$ relative to $870\ °C$ may reflect the shorter annealing interval, which produces smaller microstructural changes for a given $\Delta t$ and therefore a distribution more closely aligned with the initial dataset. One possible interpretation is that the underlying anisotropies in grain-boundary energy and mobility do not change sufficiently between 870 °C and 920 °C to alter the hierarchy of mechanisms learned by the network. Instead, temperature may primarily influence the rate at which boundary events occur rather than the descriptors that govern them.

Under this interpretation, the message-passing backbone learns transferable representations of GB interactions, while the classification head adapts to changes in event statistics associated with different processing conditions. More broadly, these results demonstrate that the learned representations generalize across a meaningful range of temperatures and annealing intervals, enabling adaptation to new datasets without retraining the entire model. Similar transfer learning behavior has been demonstrated for machine learning interatomic potentials, where models pretrained on large datasets were fine-tuned on smaller, system-specific or higher-fidelity data while retaining the learned representations of atomic environments[45,46]. Such approaches are especially important given the substantial cost and limited availability of time-resolved experimental measurements. Specifically, phase-field simulations can generate large volumes of labeled data, which could be used to pretrain the model and then fine-tune it on experimental data, in a similar way that synthetic data generated by an existing interatomic potential was used to pretrain a model[47].

Beyond prediction, the framework provides a quantitative basis for comparing experiments and simulations within a common representational space. The comparison between GNN models trained on experimental reconstructions and PF simulations reveals a striking divergence in learned feature importances. For instance, crystallographic character and network topology emerged as dominant predictors in the experimental data but contributed little when PF predictions were used as ground truth. This discrepancy suggests that basic PF formulations with isotropic properties do not fully capture the coupling between GB kinetics, crystallographic anisotropy, and evolving network topology observed in real microstructures. A natural next step is to harness this divergence to guide targeted modifications to the PF model, by incorporating misorientation- and/or network-dependent mobility functions into the PF formulation and then retraining the GNN on the updated simulation output to assess whether the feature importance rankings move closer to those obtained from experiment. Future work will incorporate GB energy and mobility anisotropy into the phase-field model[23], so that simulated and experimental boundary behavior can be compared more directly.

Although demonstrated here using synchrotron DCT of polycrystalline Fe, the topology-aware framework is not specific to either the material system or the characterization modality. Any time-resolved microstructure dataset (obtained via, e.g., HEDM[48] or in situ EBSD[49]) that can be represented as an evolving graph offers a potential application domain, provided that descriptors relevant to the governing physics are available. For example, in materials where GB complexion transitions are known to occur, such as doped alumina or tungsten alloys[50,51], boundary chemistry and segregation state would be natural features to input. In systems with strong texture[52], the deviations of individual GB misorientations from a dominant texture component may carry predictive information that is absent in a random polycrystal (such as ours). In two-phase systems[53], proximity to interphase boundaries and local phase fraction within the neighborhood are potential features. In heavily worked metals, boundary migration is driven by stored energy, and thus descriptors of the local strain field, such as intragranular misorientation or dislocation density[54,55], would also be required. Applying the approach to these and other materials will provide an opportunity to test whether the importance of network environment observed here generalizes across broader classes of microstructure evolution phenomena.

# Methods

## Data collection and preprocessing

Armco iron (99.9 wt% purity, with Mn and Ni as primary impurities) was cold-rolled to 90% reduction and annealed at 700 °C for 30 min, yielding a fully recrystallized microstructure with ~20 μm average grain size and near-random crystallographic texture. Samples were machined into 500 μm diameter rods with the rolling direction along the cylinder axis of the specimen.

In-situ grain growth experiments were conducted at beamline ID11 (ESRF) using X-ray diffraction contrast tomography (DCT). Samples were alternately mapped at room temperature and annealed at 870 °C in forming gas (Ar + 2% $H_2$) for 5 min intervals. Each DCT scan comprised 3600 images (0.1° rotation steps, 1 s exposure) with a double-crystal Si(111) monochromator set to 40 keV. Data was also collected at higher anneal times (870°C for 20 min) and higher anneal temperatures (920 °C for 5 min). Grain orientations and boundary positions were reconstructed with 0.1° and 0.75 μm spatial resolution, respectively.

Post-reconstruction processing was performed using PolyProc[56], an open-source MATLAB toolkit for the analysis of polycrystalline microstructures. Voxels were grouped into grains by merging regions with a misorientation angle below 5° and assigning each an integer grain ID. Grains with mean completeness below 0.2 were discarded as insufficiently reconstructed. The resulting grain maps were then smoothed using a phase-field-based data-processing approach[57], which assigns elevated PF mobility to low-completeness regions so that GBs, small grains, and poorly reconstructed voxels are preferentially evolved toward a smooth, space-filling microstructure. Parameters used in the smoothing procedure are given in **Supplementary Table 4**. Grains were subsequently tracked across annealing states using a graph-based tracking method[58]; see **Supplementary Table 5** for parameterization. Microstructural statistics for the experimental dataset, including grain size distributions, GB misorientation distributions, grain neighbor distributions, GB CSL types and a summary of GB topological events across all annealing states, are reported in the supplementary information (**Supplementary Figs. 8–10** and **Supplementary Tables 6–7**).

## Feature extraction

Individual GB faces are extracted from the smoothed order parameter field. The order parameters are first subjected to a threshold at $\phi = 0.2$ and the interface is identified by computing, for each neighboring grain pair $(i, j)$, the isosurface where $\phi_i - \phi_j = 0$, where $\phi_i$ and $\phi_j$ are the PF order parameters of grains $i$ and $j$, respectively. This isosurface is triangulated using a marching-cubes algorithm[59], producing a mesh for each boundary face. The mesh is then regularized using the approach described in Ref. [60].

Eight GB descriptors spanning crystallographic, topological, and geometric categories are defined and extracted from these meshes using PolyProc[56]; these are misorientation angle, Coincident Site Lattice (CSL) flag, triple-line count, quadruple junction count, Coxeter residual, GB area, GB perimeter, and curvature spread. The full definitions and extraction procedures are described in detail in Ref. [38]. Altogether, they form the GB feature set used as input to the GNN.

## Graph Neural Network framework

**Problem formulation and neighborhood selection.** As established in Results (‘Experimental representation and learning framework’), the microstructure is represented as an undirected graph $G_t = (V_t, E_t)$, where each edge carries a feature vector $\mathbf{e}_{ij} \in \mathbb{R}^8$ constructed from the descriptors described above (Methods, ‘Feature extraction’). Here we detail the prediction task. For every candidate grain pair $(i, j)$, the model assigns a label $y_{ij} \in \{0,1,2\}$ corresponding to GB persistence, appearance, and disappearance between time steps $t$ and $t + 1$. Critically, the model evaluates not only existing edges $(i, j) \in E_t$ but also non-edges within a bounded neighborhood of each grain, meaning the model must predict whether a GB that does not currently exist will form in the next time step. This requires the network to reason over the space of possible future connectivities rather than simply classifying the observed edge set.

The analysis presented in **Supplementary Fig. 4(a)** indicates that boundary events are spatially correlated over short graph distances and that a 3-hop neighborhood captures most of this correlation structure. We therefore construct model inputs as the subgraph $G_{ij}^{(3)}$ induced by the 3-hop neighborhood of each candidate pair $(i, j)$. Each microstructural state contains approximately 20,000 GBs; we extracted subgraphs only for interior boundaries whose fates could be determined in the subsequent state (i.e., both adjacent grains were interior grains and tracked through the transition). Pooling across the three transitions (state 1→2, 2→3, 3→4) yields a total of ~46,000 subgraphs. The resulting dataset is then split randomly into training (70%), validation (15%), and test (15%) sets, with all edge features standardized using training-set statistics before input to the network.

**Model architecture.** The model is a message-passing GNN[39] with $L = 3$ layers, matched to the 3-hop neighborhood size described in Results (‘Spatial extent of network effects’). As noted previously, node attributes are not included, and node representations are therefore initialized to a constant shared vector $h_i^{(0)} = \mathbf{c} \in \mathbb{R}^d$ across all nodes.

At each layer $\ell$ of the GNN, node representations are updated by aggregating the edge representations of all incident edges,

$$h_i^{(\ell)} = \mathrm{LN}\left(\mathrm{MLP}\left(\sum_{j \in \mathcal{N}(i)} \mathbf{e}_{ij}^{(\ell)}\right)\right) \tag{1}$$

where $\mathrm{LN}$ denotes layer normalization[61], MLP is Multi-Layer Perceptron[62] (a nonlinear transformation of the aggregated vector) and $\mathcal{N}(i)$ is the set of neighbors of node $i$ within the subgraph. Edge representations are then updated using the representations of their two endpoint nodes and the current edge representation,

$$\mathbf{e}_{ij}^{(\ell+1)} = \mathbf{e}_{ij}^{(\ell)} + \mathrm{LN}\left(\psi^{(\ell)}\left(h_i^{(\ell)}, h_j^{(\ell)}, \mathbf{e}_{ij}^{(\ell)}\right)\right) \tag{2}$$

where $\psi^{(\ell)}$ is a two-layer MLP. The residual connection $\mathbf{e}_{ij}^{(\ell)}$ preserves information from earlier layers across all $L$ rounds of message passing, similar to the residual edge update in gated graph ConvNets[63]. After $L$ layers, a classification head $\phi_e$ maps the final edge representation to a three-class probability distribution over the event classes using a softmax function[64],

$$\mathbf{p}_{ij} = \mathrm{softmax}\left(\phi_e\left(\mathbf{e}_{ij}^{(L)}\right)\right) \tag{3}$$

where $\mathbf{p}_{ij} = (p_{ij,0},\ p_{ij,1},\ p_{ij,2}) \in \mathbb{R}^3$ and $\sum_c p_{ij,c} = 1$. Classes $c \in \{0,1,2\}$ correspond to persistence, appearance, and disappearance, respectively. The model was implemented in PyTorch Geometric[65].

For non-edges, $\mathbf{e}_{ij}^{(0)}$ is set to a zero-initialized embedding since no boundary currently exists and no physical features can be computed. The model simultaneously classifies existing boundaries and evaluates whether such GBs that do not currently exist might form over the next annealing interval. During inference, the predicted probability distribution $\mathbf{p}_{ij}$ is used to produce an updated connectivity $\hat{E}_{t+1}$: existing edges $(i,j) \in E_t$ with high $p_{ij,2}$ are candidates for removal, and non-edges with high $p_{ij,1}$ are candidates for addition, with all remaining pairs treated as persistent edges. A flowchart of this process is shown in **Fig. 8**.

**Loss function.** Conventional graph-learning approaches optimize only predictive accuracy. Here, we augment the objective function with topology-aware constraints derived from known properties of GB networks. That is, the total training loss combines a weighted cross-entropy term with two additional penalties,

$$\mathcal{L} = \mathcal{L}_{\mathrm{wCCE}} + \lambda_1 \mathcal{L}_{\mathrm{Cox}} + \lambda_2 \mathcal{L}_{\mathrm{SV}} \tag{4}$$

where $\lambda_1$ and $\lambda_2$ are weighting coefficients. Each term is described below.

<u>Weighted cross-entropy</u>. Class imbalance is substantial in grain growth because persistence events dominate relative to formation and disappearance. Standard cross-entropy[66] therefore biases the model toward the majority class. We use a weighted cross-entropy loss[67] over the candidate set $\mathcal{A}$,

$$\mathcal{L}_{\mathrm{wCCE}} = -\frac{1}{|\mathcal{A}|} \sum_{(i,j)\in\mathcal{A}} \sum_{c\in 0,1,2} w_c \, y_{ij,c} \log p_{ij,c} \tag{5}$$

where $y_{ij,c}$ is ground-truth indicator for candidate $(i,j)$ and class $c$, and $w_c$ is the class weight. Weights are set from empirical class frequencies in the training set via normalized inverse frequency,

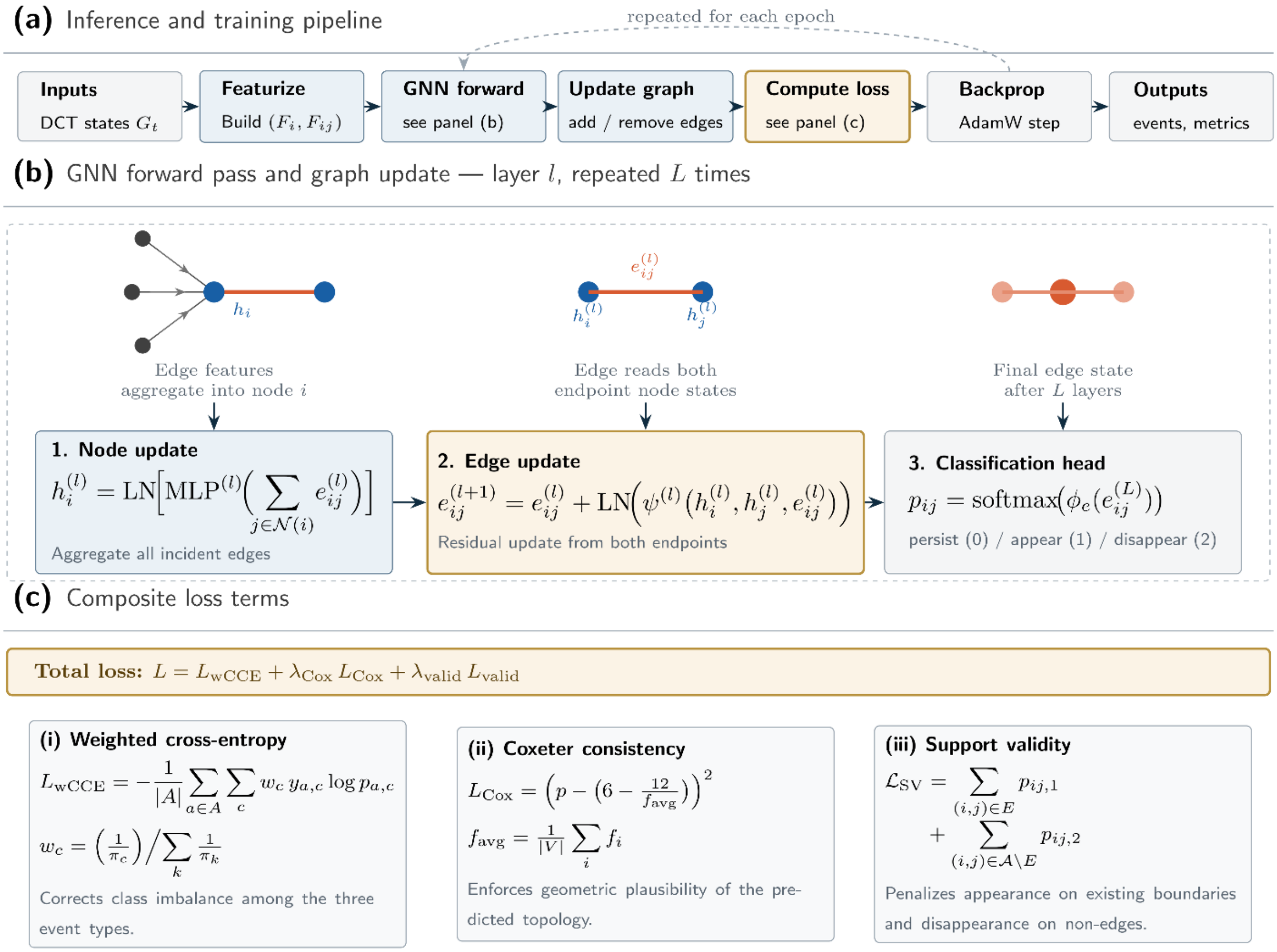

**Fig. 8.** GNN architecture and training objective. (a) Inference and training pipeline. (b) Node update, edge update, and classification head for one GNN layer. (c) Composite loss, comprising weighted cross-entropy, Coxeter consistency, and support validity terms.

$$w_c = \frac{1/f_c}{\sum_{c'} 1/f_{c'}} \tag{6}$$

where $f_c$ is the fraction of training samples belonging to class $c$. This forces errors on rare formation and disappearance events to contribute comparably to errors on the majority (persistence) class.

<u>Coxeter consistency penalty</u>. To encourage globally consistent grain topology, we add a penalty based on the polyhedral relation connecting mean grain face count and mean face-sidedness in 3D grain networks, known as the Coxeter relationship[37]. Let $\hat{f}$ denote the mean number of faces per grain implied by the predicted adjacency at the next step and let $\bar{p}$ denote the mean face-sidedness estimated from the training data as a dataset-specific constant. We penalize deviations from the relation $\bar{p} \approx 6 - 12/\hat{f}$ through

$$\mathcal{L}_{\mathrm{Cox}} = \left(\bar{p} - \left(6 - \frac{12}{\hat{f}}\right)\right)^2 \tag{7}$$

The loss term therefore penalizes global deviations from the topological self-consistency expected of a 3D space-filling grain network.

<u>Support-validity penalty</u>. A second regularizer prevents the model from assigning probability to events that are structurally impossible given the definitions of appearance and disappearance on edges versus non-edges. Let $E_t$ denote the set of observed edges at time $t$ and let $\mathcal{A} \setminus E_t$ denote the complement candidate set of non-edges within $\mathcal{A}$. Formation can only occur on non-edges, and disappearance can only occur on existing edges. We penalize violations with

$$\mathcal{L}_{\mathrm{SV}} = \sum_{(i,j) \in E_t} p_{ij,1} + \sum_{(i,j) \in \mathcal{A} \setminus E_t} p_{ij,2} \tag{8}$$

This pushes $p_{ij,1} \rightarrow 0$ on existing edges and $p_{ij,2} \rightarrow 0$ on non-edges, reducing contradictory predictions. Further details on model training and the corresponding hyperparameter values are provided in the supplementary information (**Supplementary Note 7** and **Supplementary Table 8**).

## Data availability

The data supporting the findings of this study will be made available by the authors upon reasonable request.

## Code availability

The GNN model and the trained model weights have been deposited at https://doi.org/10.13011/m3-eec1-pw63. The authors will make available, upon reasonable request, any further code used in the applications described in this work.

## Acknowledgements

This work was supported by the Army Research Office, United States, under Grant No. W911NF-22-2-0057 (graph neural network development) and by the National Science Foundation under Award No. DMR-2104786 (phase field simulation). This work used Expanse at the San Diego Supercomputer Center[68] through allocation DMR110007 from the Advanced Cyberinfrastructure Coordination Ecosystem: Services & Support (ACCESS) program[69], which is supported by U.S. National Science Foundation grants #2138259, #2138286, #2138307, #2137603, and #2138296. Y. Zhang acknowledges the financial support by a research grant (MicroAM - VIL54495) from VILLUM FONDEN and the support by Danscatt [7055–00005B] for travel to ESRF for beamtime. Y. Zhang also acknowledges the European Synchrotron Radiation Facility (ESRF) for provision of synchrotron radiation facilities under proposal HC-2933 and on beamline ID11.

## Contributions

A.J.S. led the project and contributed to its conceptualization. V.S.V. contributed to the conceptualization, developed and implemented the methodology, analyzed the data, and drafted the manuscript. Y.Z. and W.L. conducted the experiments. P.S. and K.T. provided the simulations. A.J.S., Y.Z., W.L., P.S., and K.T. contributed to manuscript revision. All authors reviewed and approved the manuscript.

## Competing interests

The authors declare no competing interests.

## Supplementary Note 1. Model features

$S_{ij}$ denotes the boundary surface shared by grains $i$ and $j$. Topological features were extracted from the voxelized grain volume. Geometric features were computed from the triangulated mesh of $S_{ij}$. The mesh consists of a list of triangle faces and their associated vertices.

| Feature | Definition | Formulation |
| --- | --- | --- |
| ***Crystallographic*** | | |
| **Misorientation angle, $\boldsymbol{\theta_{ij}}$ (°)** | Minimum rotation angle relating the crystal lattices of grains $i$ and $j$ over all symmetrically equivalent descriptions of the misorientation. | Computed in MTEX[S1] from the DCT grain orientations with cubic ($m\bar{3}m$) crystal symmetry. |
| **CSL flag, $\boldsymbol{\delta_{ij}^{\mathrm{CSL}}}$ (–)** | Binary indicator of a coincident site lattice (CSL) boundary based on Brandon’s criterion[S2]. $\Delta\theta_{ij,\Sigma}$ is the angular deviation of the measured misorientation from the ideal $\Sigma$ misorientation, evaluated with crystal symmetry, and $\Delta\theta_0 = 15°$ is the reference tolerance. | $\delta_{ij}^{\mathrm{CSL}} = 1$ if $\Delta\theta_{ij,\Sigma} \leq \Delta\theta_0 \cdot \Sigma^{-1/2}$ for any $\Sigma$ with $3 \leq \Sigma \leq 29$, and $\delta_{ij}^{\mathrm{CSL}} = 0$ otherwise. |
| ***Topological*** | | |
| **Triple-line count, $\boldsymbol{N_{ij}^{\mathrm{TL}}}$ (–)** | Number of distinct triple-line segments bounding $S_{ij}$. A triple line is a curve along which three grains meet. | |
| **Quadruple junction count, $\boldsymbol{N_{ij}^{\mathrm{QJ}}}$ (–)** | Number of quadruple junctions on the periphery of $S_{ij}$. A quadruple junction is a point at which four grains meet. | |
| **Coxeter residual, $\boldsymbol{r_{ij}^{\mathrm{Cox}}}$ (–)** | Deviation of the edge count of $S_{ij}$ from the value predicted by Coxeter’s relationship[S3] for 3D space-filling polyhedra. $p_{ij}$ is the number of edges of $S_{ij}$, $f_i$ and $f_j$ are the numbers of faces of grains $i$ and $j$, and $f_{ij}^{H}$ is their harmonic mean. | $r_{ij}^{\mathrm{Cox}} = p_{ij} - \left(6 - \frac{12}{f_{ij}^{H}}\right)$<br>$f_{ij}^{H} = \frac{2f_i f_j}{f_i + f_j}$ |
| ***Geometric*** | | |
| **Boundary area, $\boldsymbol{A_{ij}}$ ($\boldsymbol{\mu m^2}$)** | Total area of the triangulated mesh of $S_{ij}$ | |
| **Boundary perimeter, $\boldsymbol{P_{ij}}$ (μm)** | Total length of the outer boundary of the mesh of $S_{ij}$. | |
| **Curvature spread, $\boldsymbol{\sigma_{H,ij}}$ ($\boldsymbol{\mu m^{-1}}$)** | Area-weighted standard deviation of mean curvature over $S_{ij}$. The principal curvatures $\kappa_{1,k}$ and $\kappa_{2,k}$ of triangle $k$ were obtained from a quadratic polynomial fitted to the mesh in the neighborhood of $k$. $A_k$ is the area of triangle $k$, and $\overline{H}_{ij}$ is the area-weighted mean curvature. | $\sigma_{H,ij} = \sqrt{\frac{\sum_k A_k \left(H_k - \overline{H}_{ij}\right)^2}{\sum_k A_k}}$<br>$H_k = \frac{\kappa_{1,k} + \kappa_{2,k}}{2}$<br>$\overline{H}_{ij} = \frac{\sum_k A_k H_k}{\sum_k A_k}$ |

**Supplementary Table 1.** Definitions and mathematical formulations of the eight grain boundary descriptors retained after downselection.

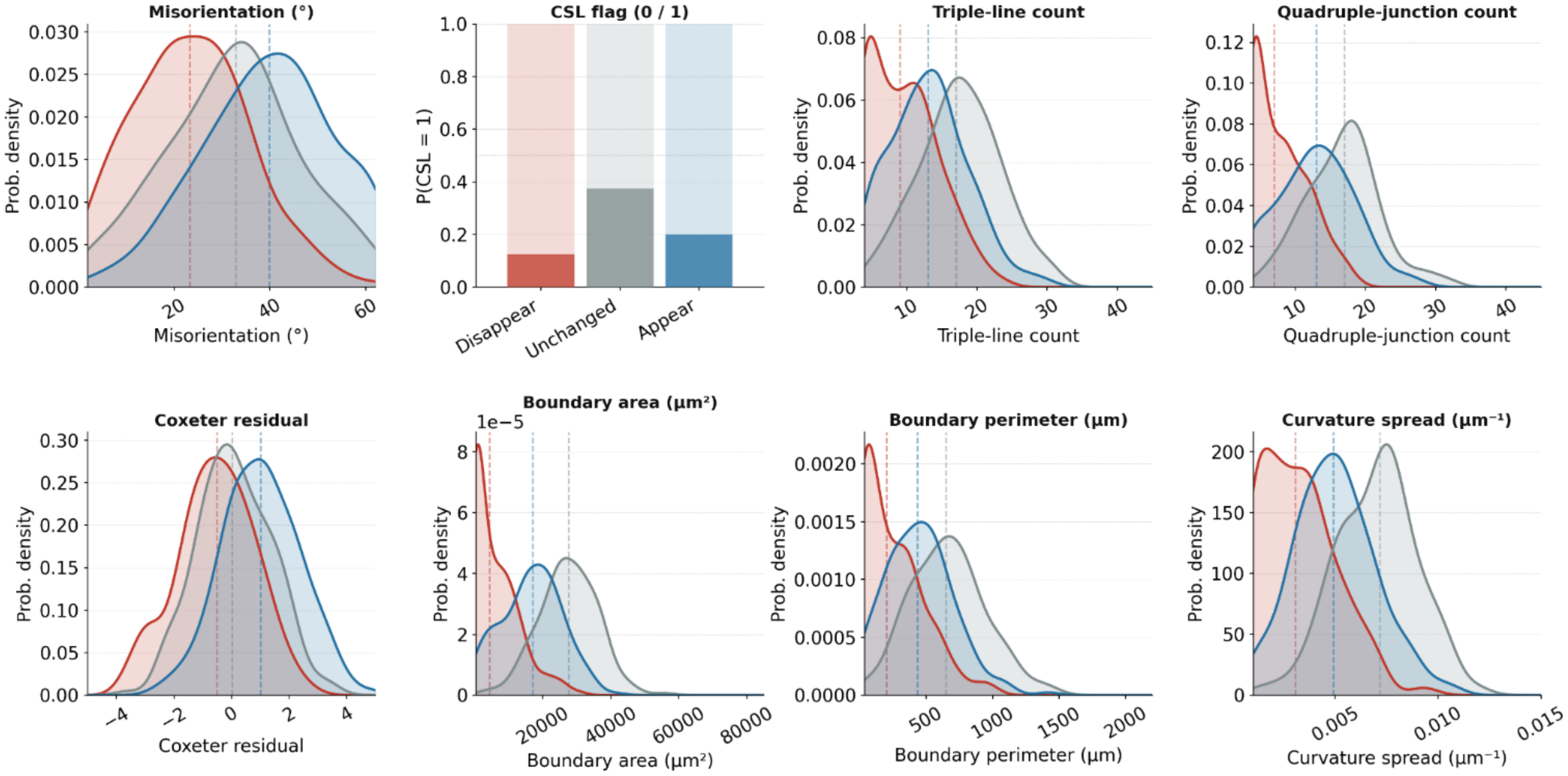

**Supplementary Fig. 1.** Distributions of eight GB features by event class: disappearing (red), unchanged (green), and appearing (blue) boundaries. Continuous features are shown as kernel density estimates; dashed vertical lines mark the class means.

## Supplementary Note 2. Other trained models

As a baseline for comparison, we trained a proof-of-concept model using the same graph neural network architecture described in Methods, ‘Graph Neural Network framework,’ but optimized with a standard (unweighted) cross-entropy loss rather than the topology-aware objective. The cross-entropy loss term is

$$\mathcal{L}_{\mathrm{CCE}} = -\frac{1}{|\mathcal{A}|} \sum_{(i,j)\in\mathcal{A}} \sum_{c\in 0,1,2} y_{ij,c} \log p_{ij,c} \tag{S1}$$

where $y_{ij,c}$ is the ground-truth indicator for candidate $(i,j)$ and class $c$, and $\mathcal{A}$ is the candidate set of boundaries in the dataset. The results of training are presented in **Supplementary Fig. 2**. Since the model uses a simpler loss function, we trained to 800 epochs to assess whether the model would converge beyond the 220 epochs shown in the main text.

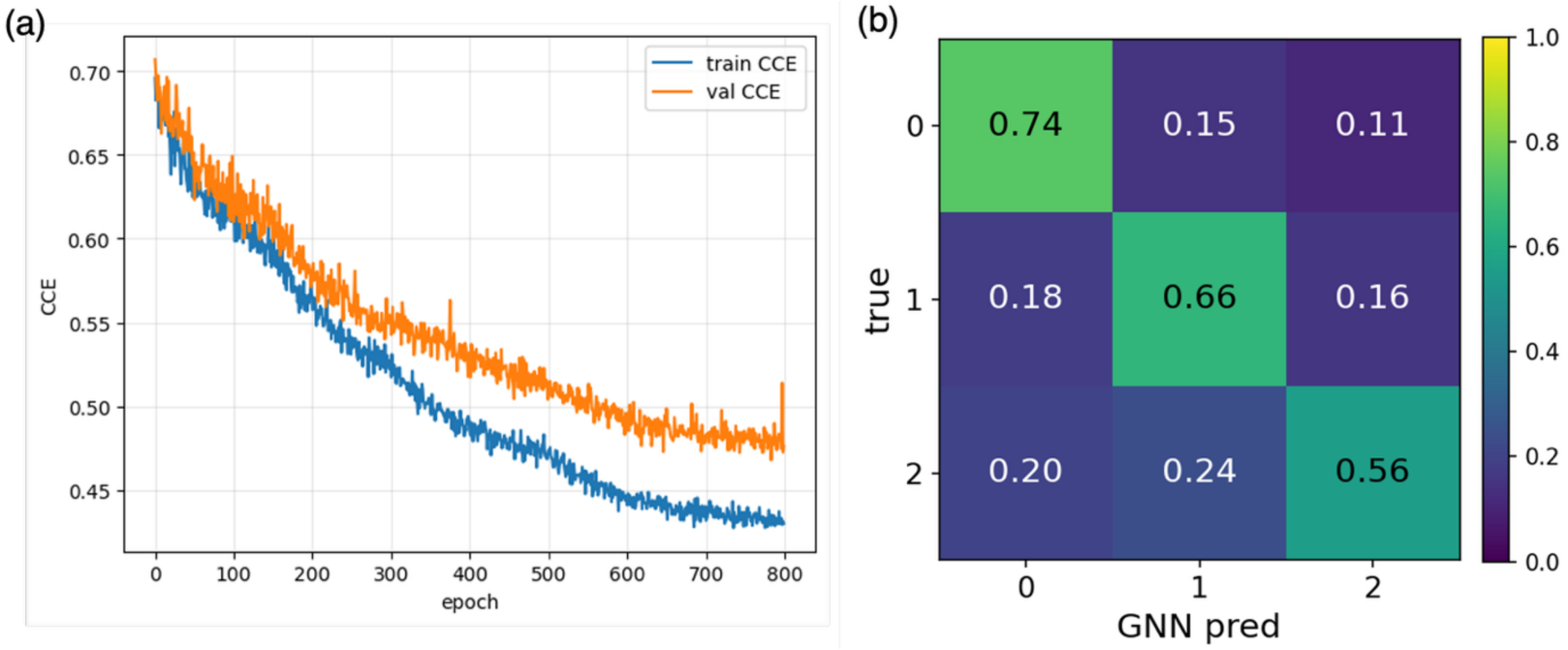

**Supplementary Fig. 2.** Training curves and confusion matrix for the simple proof-of-concept model. (a) Training and validation categorical cross-entropy (CCE) loss over 800 epochs. (b) Normalized confusion matrix on the held-out test set, with true positive rates of 0.74, 0.66, and 0.56 for persistence, appearance, and disappearance, respectively.

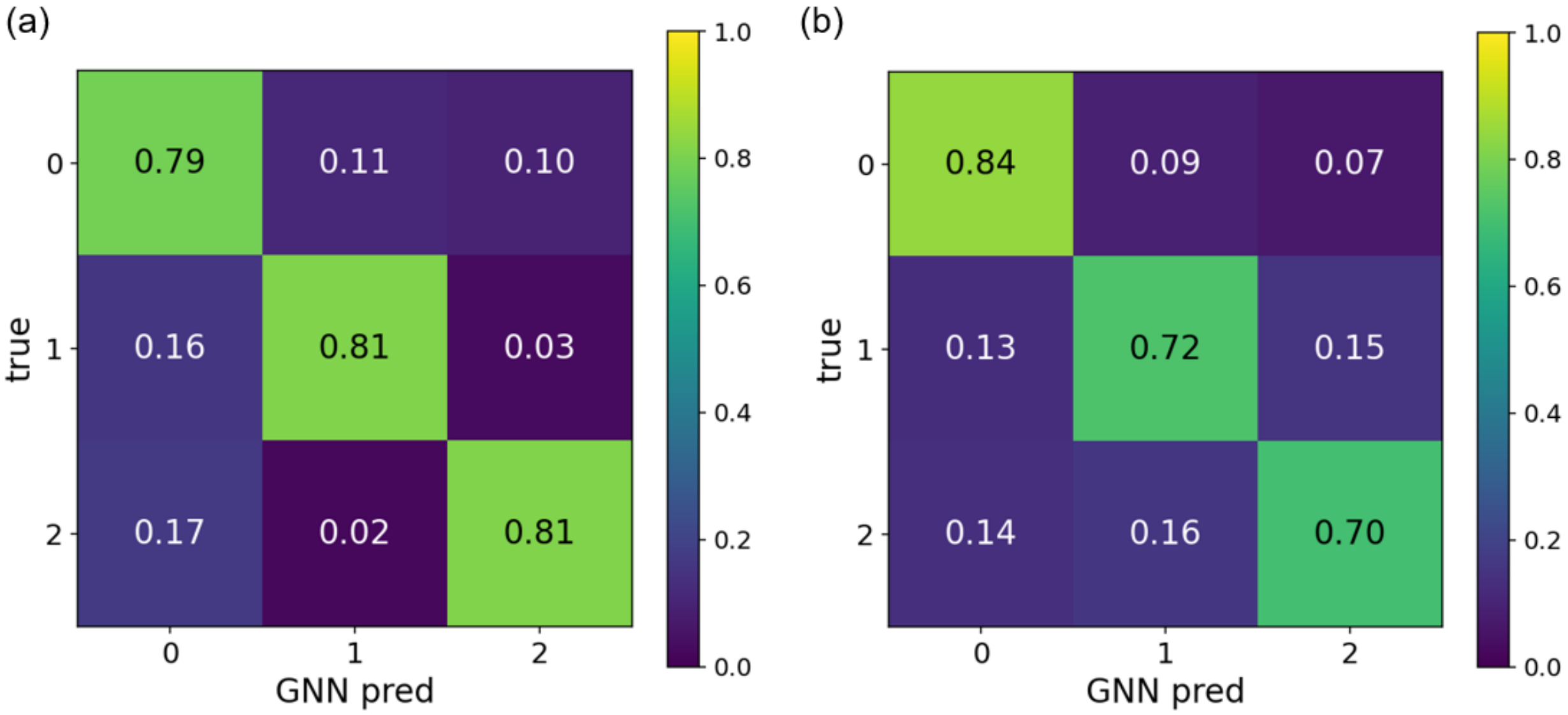

**Supplementary Fig. 3.** Normalized confusion matrices on the test set for models trained with (a) weighted categorical cross-entropy and the support-validity penalty, $\mathcal{L}_{\text{wCCE}} + \mathcal{L}_{\text{SV}}$, and (b) weighted categorical cross-entropy and the Coxeter penalty, $\mathcal{L}_{\text{wCCE}} + \mathcal{L}_{\text{Cox}}$. Rows correspond to true classes and columns to GNN predictions (“pred”): persistence ($y_{ij} = 0$), appearance ($y_{ij} = 1$), and disappearance ($y_{ij} = 2$).

| Loss function | Class | Precision | True positive rate | F1 | Macro-F1 | Balanced accuracy |
| --- | --- | --- | --- | --- | --- | --- |
| **(Supplementary Fig. 2)** | Persistence ($y_{ij} = 0$) | 0.84 | 0.74 | 0.79 | 0.63 | 0.65 |
| | Appearance ($y_{ij} = 1$) | 0.41 | 0.66 | 0.51 | | |
| | Disappearance ($y_{ij} = 2$) | 0.62 | 0.56 | 0.59 | | |
| **(Fig. 3(b))** | Persistence ($y_{ij} = 0$) | 0.88 | 0.78 | 0.83 | 0.68 | 0.70 |
| | Appearance ($y_{ij} = 1$) | 0.47 | 0.67 | 0.55 | | |
| | Disappearance ($y_{ij} = 2$) | 0.67 | 0.66 | 0.66 | | |
| **(Supplementary Fig. 3(a))** | Persistence ($y_{ij} = 0$) | 0.87 | 0.79 | 0.83 | 0.78 | 0.80 |
| | Appearance ($y_{ij} = 1$) | 0.65 | 0.81 | 0.72 | | |
| | Disappearance ($y_{ij} = 2$) | 0.77 | 0.81 | 0.79 | | |
| **(Supplementary Fig. 3(b))** | Persistence ($y_{ij} = 0$) | 0.90 | 0.84 | 0.87 | 0.74 | 0.75 |
| | Appearance ($y_{ij} = 1$) | 0.55 | 0.72 | 0.62 | | |
| | Disappearance ($y_{ij} = 2$) | 0.74 | 0.70 | 0.72 | | |
| **(Fig. 3(c))** | Persistence ($y_{ij} = 0$) | 0.90 | 0.86 | 0.88 | 0.83 | 0.85 |
| | Appearance ($y_{ij} = 1$) | 0.72 | 0.85 | 0.78 | | |
| | Disappearance ($y_{ij} = 2$) | 0.85 | 0.84 | 0.84 | | |

**Supplementary Table 2.** Per-class precision, true positive rates, and F1 score on the test set for each loss function presented in the order of their appearance in the main text.

The true positive rate of class $c$ is $R_c = \mathrm{TP}_c/(\mathrm{TP}_c + \mathrm{FN}_c)$ and was read directly from the diagonal of the row-normalized confusion matrix. Precision is $P_c = \mathrm{TP}_c/(\mathrm{TP}_c + \mathrm{FP}_c)$ and was computed as $P_c = n_c R_{cc} / \sum_k n_k R_{kc}$, where $R_{kc}$ is the fraction of class $k$ predicted as class $c$ and $n_k$ is the number of boundaries in class $k$. $F1_c = 2P_c R_c/(P_c + R_c)$. Macro-F1 and balanced accuracy are the unweighted means of $F1_c$ and $R_c$ over the three classes, respectively.

## Supplementary Note 3. Feature importances

Gradient-based saliency is computed by backpropagating the predicted class logit through the full message-passing network to the input edge feature vector $e_{ij}^{(0)}$, yielding the partial derivative of each class logit with respect to each of the eight input descriptors; the sign and magnitude of this gradient indicate whether a feature pushes the prediction toward or away from a given class.

Permutation importance is computed by randomly shuffling each feature across the test set, one at a time, and measuring the resulting drop in macro-F1 score relative to the unshuffled model; larger drops indicate greater reliance on that feature for accurate prediction across all three event classes.

## Supplementary Note 4. Spatial correlation of topological events

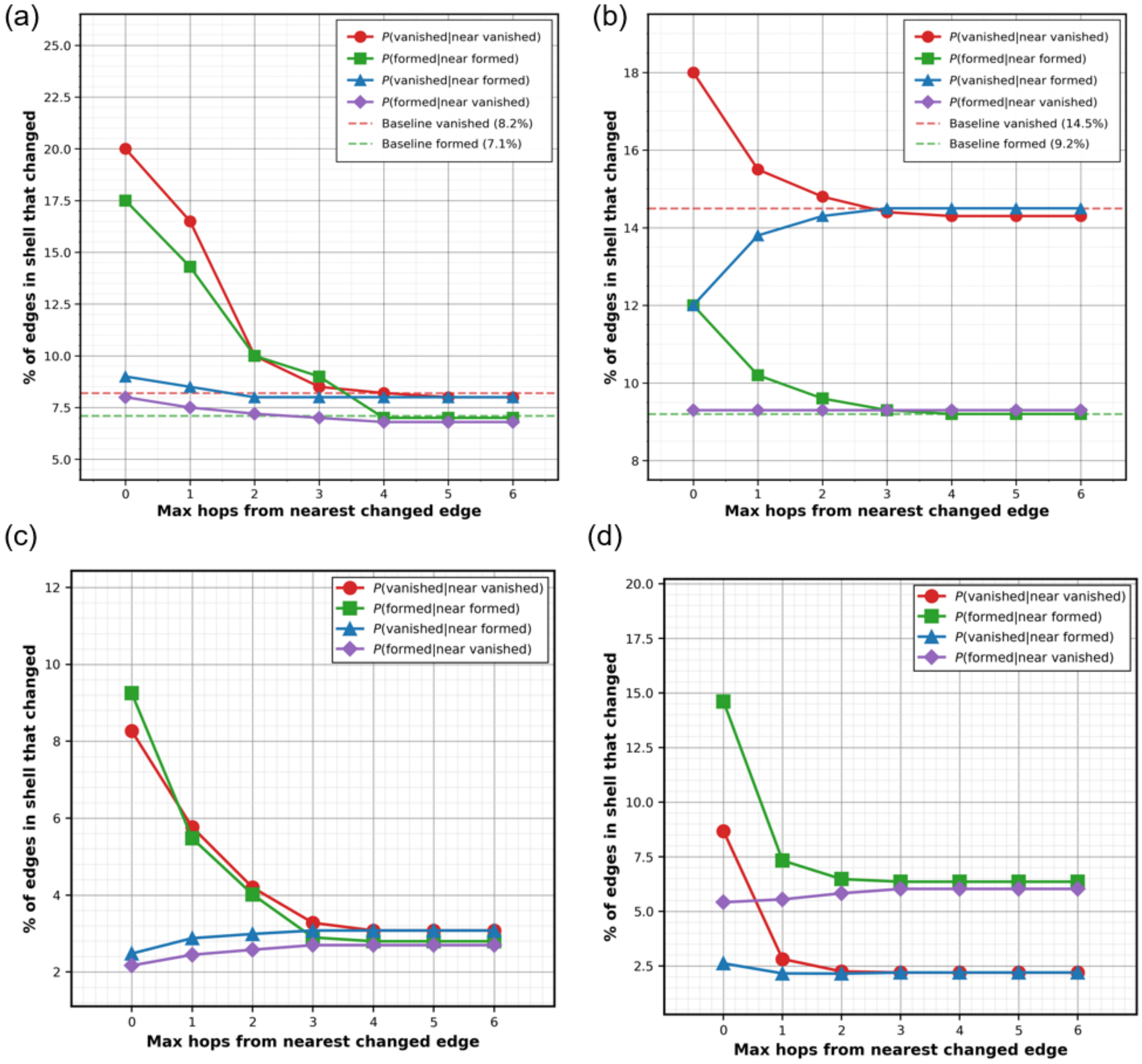

**Supplementary Fig. 4.** Spatial correlation of topological events evaluated from time-steps $1 \rightarrow 2$. Conditional probability that a boundary within $d$ hops of a changed edge is itself changed, for vanishing and formation events. (a, c) Short anneal (870 °C, 5 min); (b, d) longer anneal (870 °C, 20 min). (c, d) Same as (a, b), excluding all GB events within one hop of a vanished grain. Dashed lines in (a) and (b) indicate dataset baseline rates for vanishing (8.2% and 14.5%) and formation (7.1% and 9.2%), respectively.

### Baseline calculation

The baseline conditional probability for each grain boundary class is the weighted average of conditional probabilities across all proximity shells, where each shell is weighted by its population size. Mathematically, $P_{\text{baseline}}(c \mid k) = \frac{\sum_d n(d) \cdot P(c|k,d)}{\sum_d n(d)}$, where $n(d)$ is the number of edges at proximity distance $d$, and $P(c \mid k, d)$ is the observed conditional probability for class $c$ given boundary type $k$ at distance $d$.

## Feature importances by topological distance

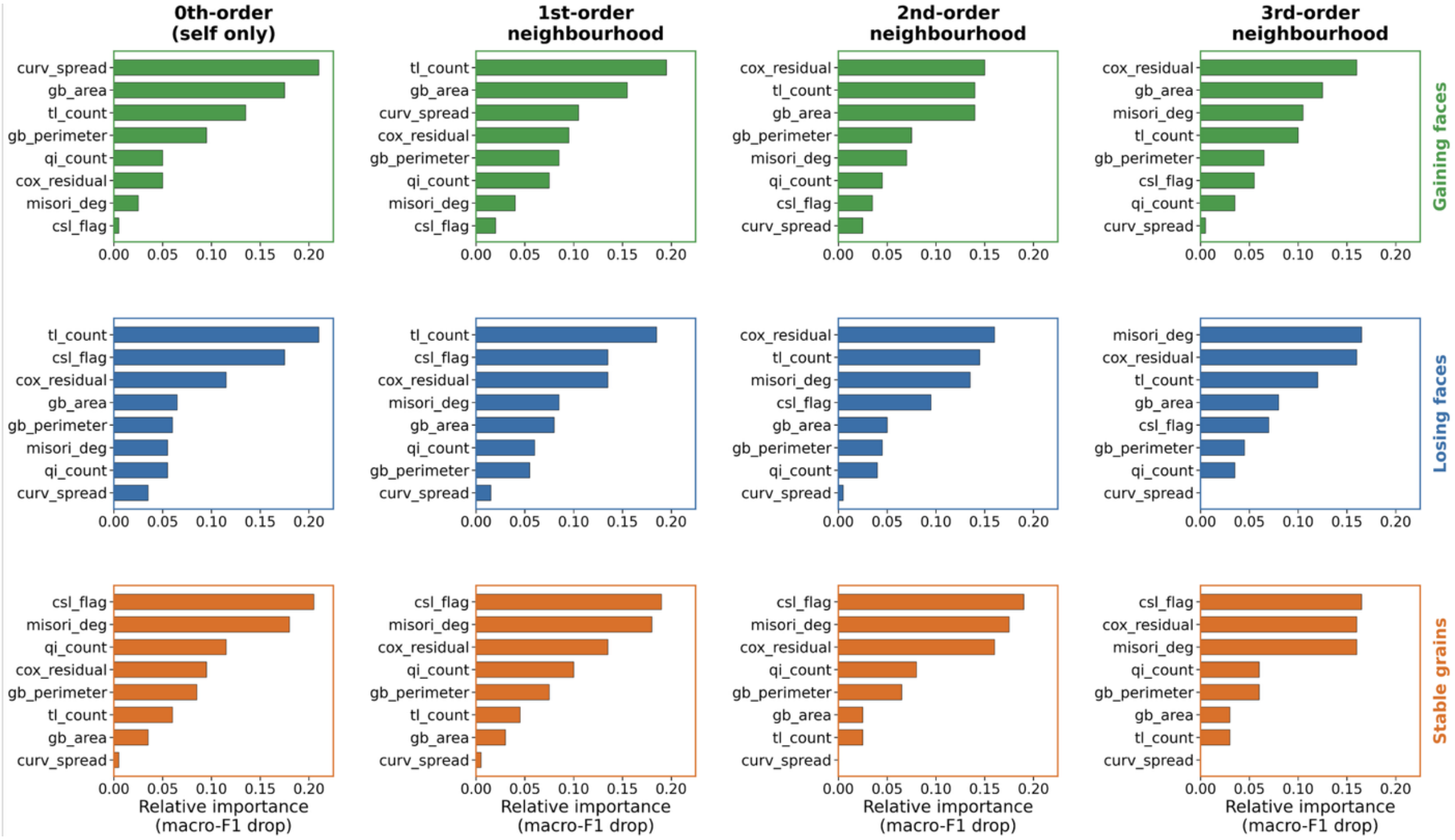

**Supplementary Fig. 5.** Permutation feature importance for GB descriptors as a function of neighborhood order, computed separately for grains gaining faces (green), losing faces (blue), and maintaining faces (orange). Importances computed using ensembles incorporating progressively larger neighborhoods. Each panel reports relative importance as the drop in macro-F1 score upon permutation of each feature.

## Supplementary Note 5. Transfer learning across experimental conditions

We decomposed the trained network into two parts: a message-passing backbone $\Phi$ that maps input edge features to latent representations, and a classification head $\phi_e$ that produces event probabilities. During transfer, we froze $\Phi$ and fine-tuned only $\phi_e$ on the target dataset. This is justified because the backbone captures GB interactions governed by the same physical mechanisms, while the classification head adapts to dataset-specific class statistics and feature distributions. Freezing the backbone also reduces overfitting on small target datasets, which is critical when experimental (here, synchrotron) data is limited. The weighted cross-entropy is recomputed using class frequencies from the target dataset.

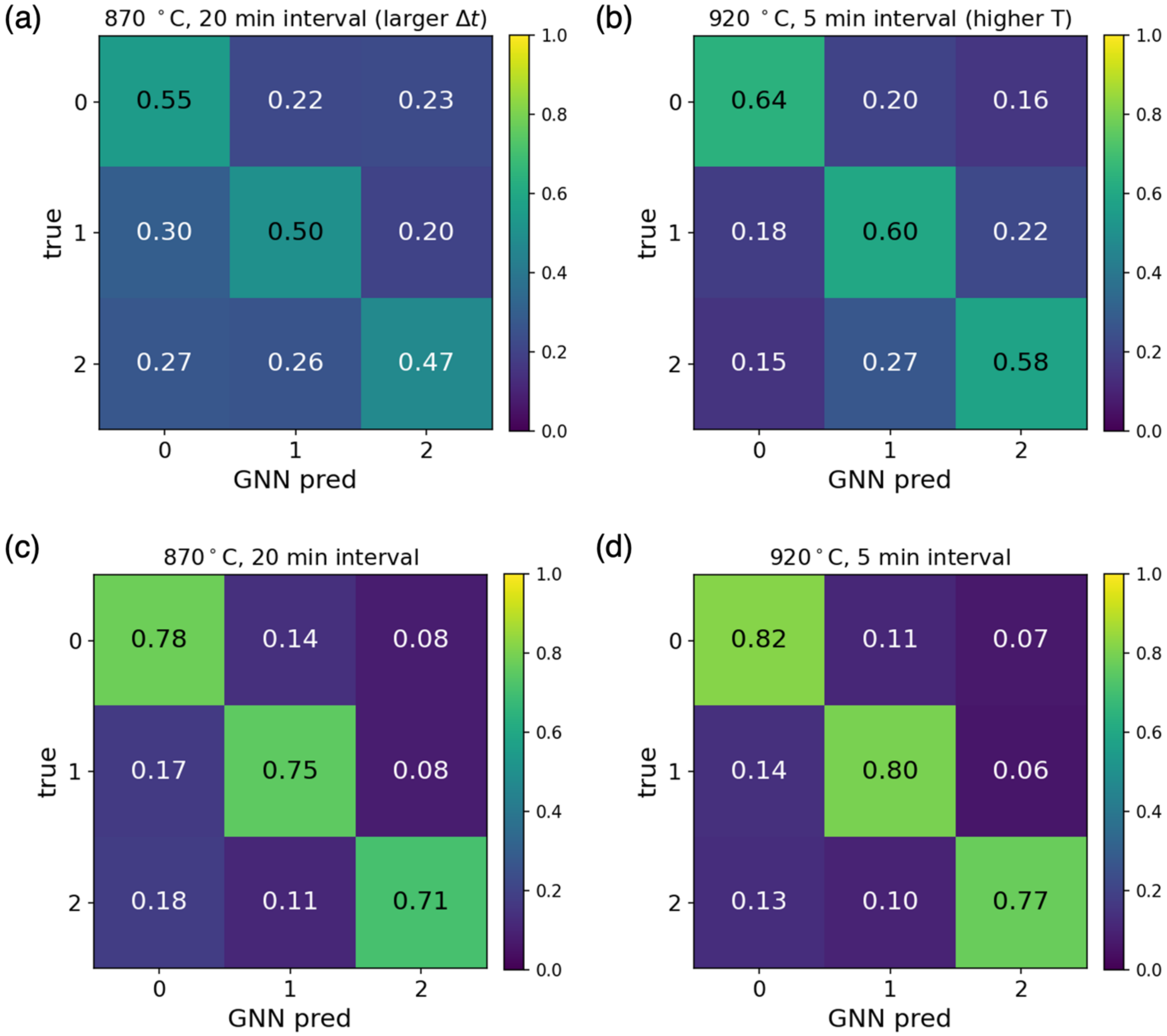

**Supplementary Fig. 6.** Confusion matrices of GNN-predicted (denoted GNN pred) versus true GB class (from the experiment) before (a, b) and after (c, d) transfer learning, for two conditions: 870 °C with a 20 min. sampling interval (a, c) and 920 °C with a 5 min. sampling interval (b, d).

## Supplementary Note 6. Phase field simulation

The multi-order-parameter model of Moelans et al. [S4] was used to simulate normal grain growth, starting from the initial grain structure measured by DCT. Grains are represented by a set of order parameters, $\eta_{\{1,2,\ldots N\}}$, where inside a grain, $\eta_i = 1$ and $\eta_{\{j \neq i\}} = 0$. Grain boundaries are diffuse, involving a smooth transition across a narrow region where $\eta_i$ goes from 0 to 1 while $\eta_j$ goes from 1 to 0. The free energy of the system is given by

$$F = \int \left[ f_{\text{bulk}} + f_{\text{gradient}} \right] \mathrm{d}V, \tag{S2}$$

where $f_{\text{bulk}}$ and $f_{\text{gradient}}$ are the bulk and gradient energy terms, respectively. The bulk energy term is a multi-well function with bulk energy coefficient $W$:

$$f_{\text{bulk}} = W \left[ \frac{1}{4} + \sum_{i=1}^{N} \left( \frac{\eta_i^4}{4} - \frac{\eta_i^2}{2} \right) + \frac{3}{2} \sum_{i=1}^{N} \sum_{j>i}^{N} \left( \eta_i^2 \eta_j^2 \right) \right]. \tag{S3}$$

The gradient energy term localizes the grain boundaries to a finite region and is given by

$$f_{\text{gradient}} = \frac{\kappa}{2} \sum_{i=1}^{N} |\nabla \eta_i|^2, \tag{S4}$$

where $\kappa$ is the gradient energy coefficient. The order parameters evolve according to a set of Allen-Cahn equations:

$$\frac{\partial \eta_i}{\partial t} = -L \frac{\delta F}{\delta \eta_i} = -L \left[ W \left( \eta_i^3 - \eta_i + 3 \sum_{j \neq i}^{N} \eta_i \eta_j^2 \right) - \kappa \nabla^2 \eta_i \right], \tag{S5}$$

where $L$ is a kinetic coefficient.

The model parameters are related to the grain boundary energy, grain boundary mobility, and diffuse interface width ($\gamma_{\text{GB}}$, $M$, and $l_{\text{GB}}$, respectively) as follows[S4]:

$$\gamma_{\text{GB}} = \frac{\sqrt{2}}{3} \sqrt{W \kappa}, \tag{S6}$$

$$M = \frac{3\sqrt{2}}{2} \sqrt{\frac{\kappa}{W}} L, \tag{S7}$$

$$l_{\text{GB}} = \sqrt{\frac{8\kappa}{W}}, \tag{S8}$$

The dimensions of $W$ are energy per volume, and the dimensions of $\kappa$ are energy per length. The parameters used for the simulations are given in **Supplementary Table 3**. The simulation was performed using nondimensionalized parameters; nondimensional quantities are marked with a superscript star (*). The simulation was stopped based on comparison of the grain boundary area with experiment; $t^* = 30$ corresponded to state 4 (20 min of annealing time). The comparison with experiment set the time scale for the simulation, allowing calculation of the dimensional values of the model parameters (see **Supplementary Table 3**). We assumed an isotropic grain boundary energy of 1.10 J $m^{-2}$.

| Parameter | Dimensionless Value | Value |
| --- | --- | --- |
| **Grain boundary energy, $\boldsymbol{\gamma}_{\mathbf{GB}}$** | $\gamma^*_{\mathrm{GB}} = 0.08333$ | $1.10$ J $m^{-2}$ |
| **Grain boundary mobility, $\boldsymbol{M}$** | $M^* = 0.375$ | $5.63 \cdot 10^{-13}$ $m^4$ $J^{-1}$ $s^{-1}$ |
| **Diffuse grain boundary width, $\boldsymbol{l}_{\mathbf{GB}}$** | $l^*_{\mathrm{GB}} = 0.25 = 4\Delta x^*$ | $10$ μm |
| **Bulk energy density coefficient, $\boldsymbol{W}$** | $W^* = 2.0$ | $6.6 \cdot 10^5$ J $m^{-3}$ |
| **Gradient energy coefficient, $\boldsymbol{\kappa}$** | $\kappa^* = 0.015625$ | $8.25 \cdot 10^{-6}$ J $m^{-1}$ |
| **Kinetic coefficient, $\boldsymbol{L}$** | $L^* = 2.0$ | $7.58 \cdot 10^{-8}$ $m^3$ $J^{-1}$ $s^{-1}$ |
| **Length scale, $\boldsymbol{l}_{\mathbf{0}}$** | - | $40$ μm |
| **Finite difference grid spacing, $\boldsymbol{\Delta x}$** | $\Delta x^* = 0.0625$ | $2.5$ μm |
| **Forward-Euler time step, $\boldsymbol{\Delta t}$** | $\Delta t^* = 0.01$ | $0.4$ s |
| **Time scale, $\boldsymbol{t}_{\mathbf{0}}$** | - | $40$ s |

**Supplementary Table 3.** Parameters used in the phase-field simulation.

## Simulation setup

The initial condition for the simulations was generated from the grain ID map resulting from segmentation of the DCT data (described in Methods, ‘Data collection and preprocessing’). For numerical tractability, multiple grains needed to be assigned to each order parameter. Each grain ID was assigned to an order parameter by first computing an adjacency matrix: grains within 40 voxels of one another were considered adjacent. Then, a greedy graph coloring algorithm assigns the grains to the smallest number of order parameters such that no two adjacent grains are represented by the same order parameter. After determining which grains are assigned to each order parameter, the order parameters are set to 1 inside their grains and 0 elsewhere. The order parameter with index 1, $\eta_1$, represented the empty space surrounding the sample and did not contain any other grains. Finally, the order parameters were upscaled using linear interpolation to reach the desired simulation resolution, such that the average grain diameter in state 1 was twice the diffuse interface width.

Zero-flux boundary conditions were imposed where the grains intersected the void phase by setting the mobility to zero in the void phase, i.e., $M^* = 0$ when $\eta_1 = 1$. This ensured that the void phase did not evolve, and the grains did not grow outside of the sample volume.

Equation S5 was integrated using an explicit forward-Euler scheme with a fixed timestep of $\Delta t^* = 0.01$. The spatial discretization used finite differences with a grid spacing of $\Delta x^* = 0.0625$, such that the diffuse grain boundary width was 4 voxels. During the simulation, the grains were remapped onto different order parameters to prevent coalescence. The remapping procedure first segmented the grains based on the largest order parameter in each voxel, then assigned each grain a unique grain ID. Then, the order parameter assignment procedure was repeated as described above for the initial condition, using an exclusion distance of 60 voxels. The remapping procedure was performed at $t^* = 10$ and 20. The number of order parameters was 75, 34, and 31 at $t^* = 0$, 10, and 20, respectively.

## Analysis of the phase field simulation using GNN

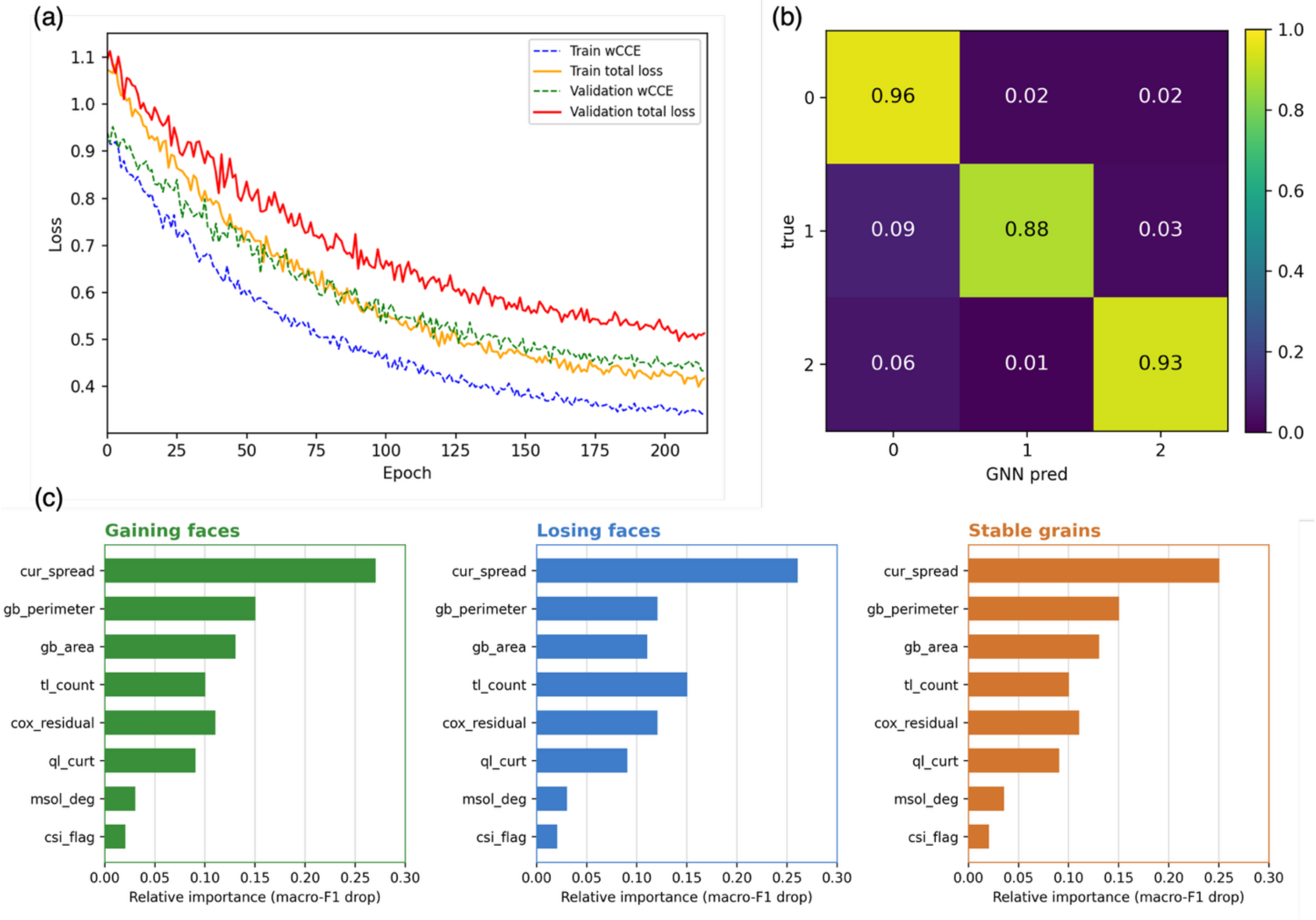

**Supplementary Fig. 7.** (a) Training and validation loss curves over 215 epochs, showing weighted categorical cross-entropy $\mathcal{L}_{wCCE}$ and total loss $\mathcal{L}$ for both splits. (b) Confusion matrix of the predictions of the GNN trained on the PF data (“GNN pred”) versus PF prediction (“true”). (c) Relative feature importance, measured as macro-$F_1$ drop upon feature removal, evaluated on the subset of grains that gain (green), lose (blue), and maintain faces (orange).

## Data pre-processing

| Parameter | Value | Description |
| --- | --- | --- |
| $\boldsymbol{n_{step}}$ | 50 | Number of smoothing iterations |
| $\boldsymbol{a}$ | 0.3 | Lower completeness threshold |
| $\boldsymbol{b}$ | 0.8 | Upper completeness threshold |
| $\boldsymbol{M_{min}}$ | 0.5 | Minimum mobility |

**Supplementary Table 4.** Parameters used in the phase-field-based smoothing procedure[S5].

| Parameter | Value | Description |
| --- | --- | --- |
| **Message-passing iterations** | 3 | Number of message-passing rounds during graph matching |
| $\boldsymbol{\lambda}$ | 0.125 | Neighborhood consensus weight |

**Supplementary Table 5.** Parameters used in the graph-based grain tracking procedure. The value of $\lambda$ is the same as the default value used in Ref. [S6].

## Basic statistics

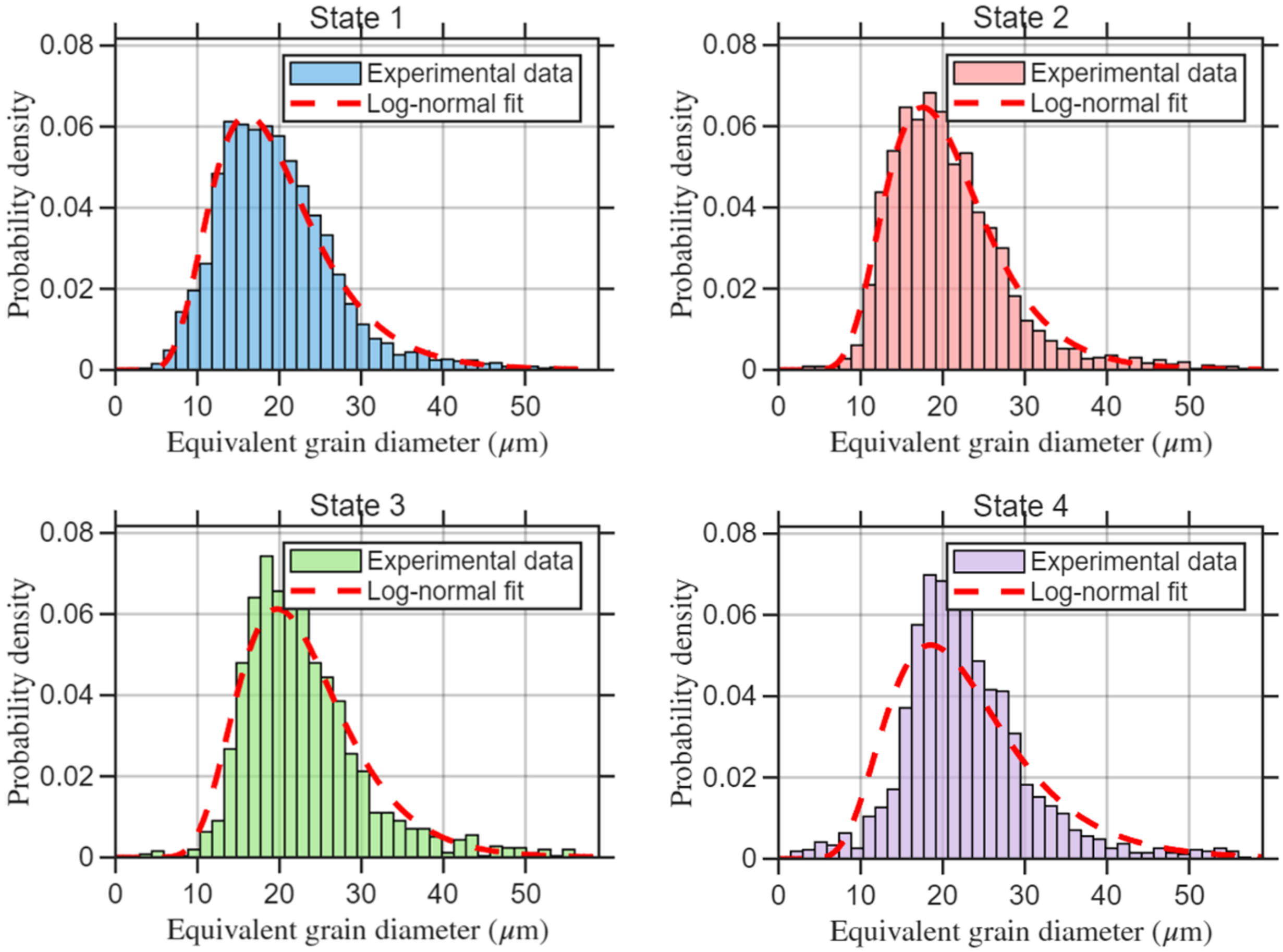

**Supplementary Fig. 8.** Grain size distributions for all interior grains in the four microstructural states during grain growth. Histograms represent the probability density $p(x)$ of equivalent grain diameters for states 1–4. The experimental data (bars) are fitted with log-normal distributions (red dashed lines) to highlight the progressive departure of the measured distributions from log-normal behavior. Mean grain size $\bar{d}$ increases monotonically with time: State 1, $\bar{d} = 19.5 \pm 8.2\ \mu$m → State 2, $\bar{d} = 21.3 \pm 9.1\ \mu$m → State 3, $\bar{d} = 22.8 \pm 9.7\mu$m → State 4, $\bar{d} = 24.1 \pm 10.3\ \mu$m.

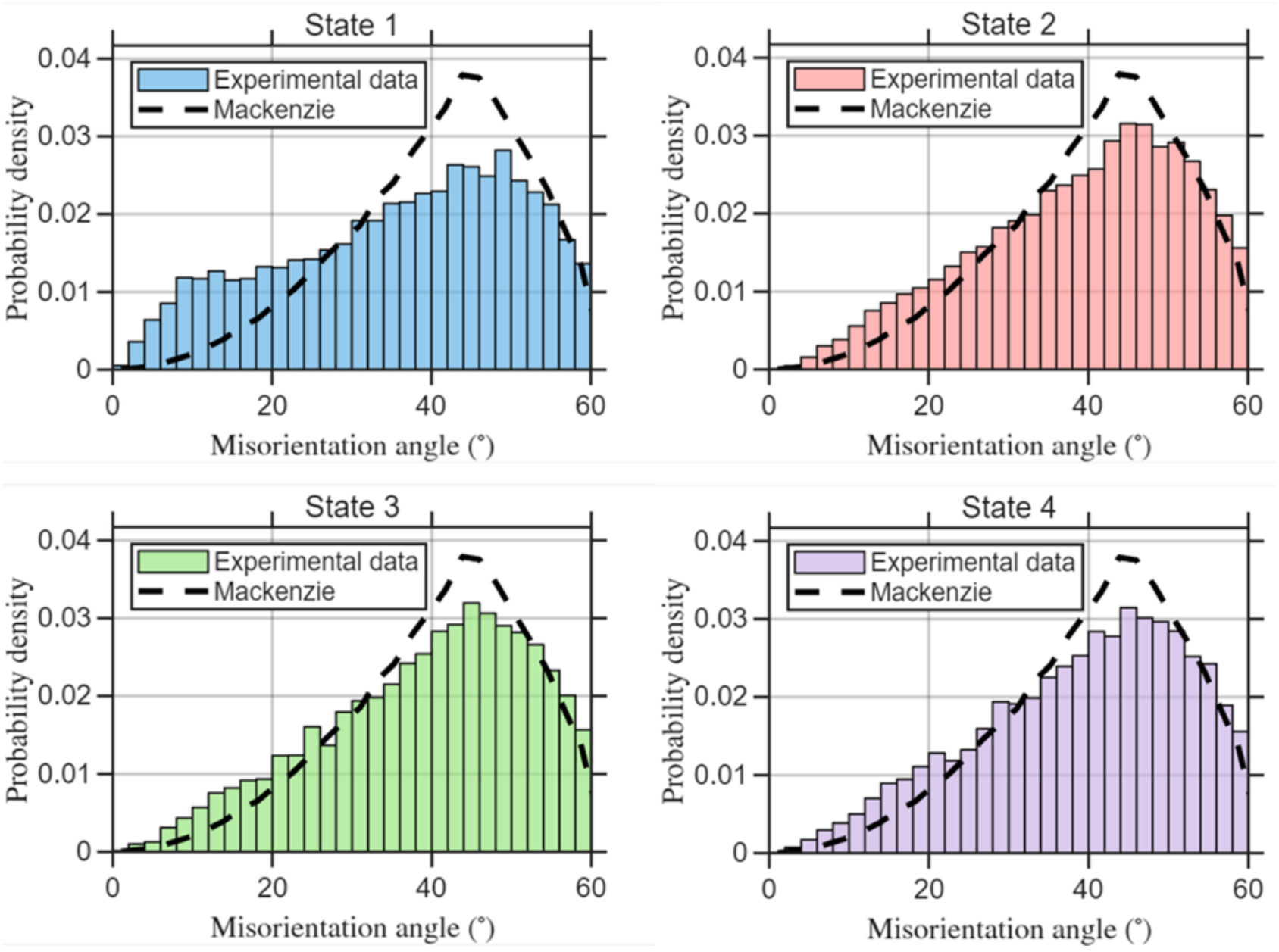

**Supplementary Fig. 9.** GB misorientation distributions for all interior grains across states 1–4. The histograms show the probability density of misorientation angles. The Mackenzie distribution[S7] for randomly oriented cubic crystals is shown for reference (black dashed line).

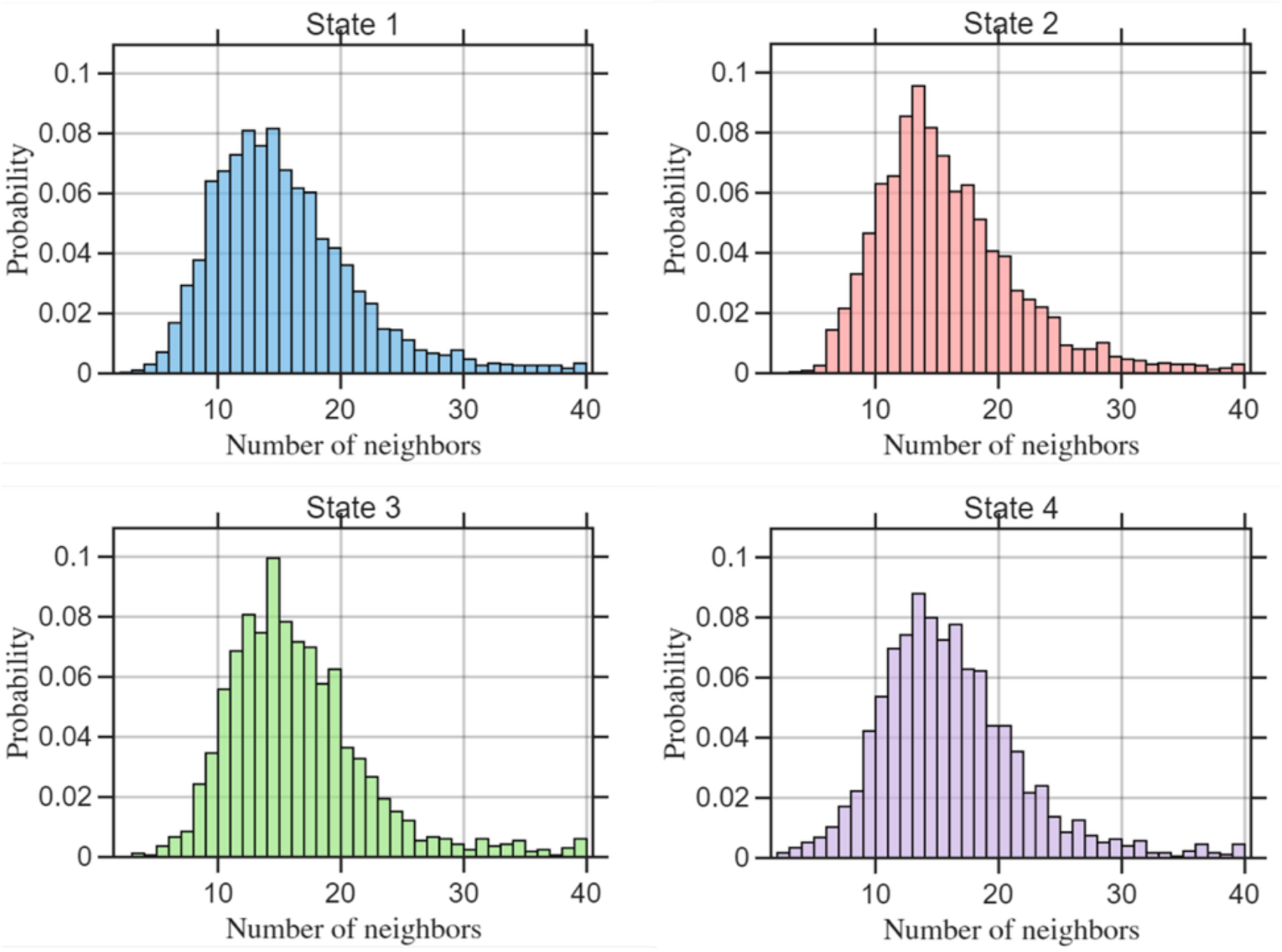

**Supplementary Fig. 10.** Grain neighbor distributions for the ensemble of interior grains in states 1–4, depicting the probability of a grain having a given number of neighbors. The mean number of neighbors evolves as State 1, $\bar{n} = 14.2 \pm 5.8$ → State 2, $\bar{n} = 15.1 \pm 6.3$ → State 3, $\bar{n} = 14.8 \pm 6.1$ → State 4, $\bar{n} = 15.3 \pm 6.4$.

| State | # boundaries appeared | # boundaries disappeared | # boundaries unchanged |
| --- | --- | --- | --- |
| **1→2** | 3916 | 7979 | 23246 |
| **2→3** | 4856 | 10765 | 16397 |
| **3→4** | 6093 | 5957 | 15296 |

**Supplementary Table 6.** Grain boundary topological events across states 1–4, quantifying the total number of boundaries that appear, disappear, and remain unchanged during microstructural evolution.

| Boundary type | Proportion (%) |
| --- | --- |
| Σ3 | 2.40 |
| Σ5 | 0.69 |
| Σ7 | 1.16 |
| Σ9 | 0.95 |
| Σ11 | 0.71 |
| Σ13 | 0.81 |
| Σ15–Σ29 | 4.31 |
| **Total CSL (Σ3–Σ29)** | 11.03 |
| **Random high-angle** | 81.4 |

**Supplementary Table 7.** Proportion (by number) of CSL boundaries after annealing at 870 °C for 5 min.

## Supplementary Note 7. Model training and hyperparameters

The model is optimized using AdamW[S8] with a learning rate of $10^{-3}$, cosine learning-rate decay, and early stopping based on validation macro-$F_1$ across all three event classes. Gradients are clipped at a maximum norm of 1.0 to stabilize training. Training and evaluation were performed on a single NVIDIA RTX 4080 GPU with 16 GB of VRAM, paired with an AMD Ryzen 7 7700X CPU and 64 GB of system RAM. The full set of model hyperparameters is reported in **Supplementary Table 8**.

| Hyperparameter | Value |
| --- | --- |
| **Hidden dimension $d$** | 64 |
| **Number of layers L** | 3 |
| **MLP layers per message step** | 2 |
| **Activation** | ReLU |
| **Classification head layers** | 2 |
| **Optimizer** | AdamW |
| **Learning rate** | $10^{-3}$ |
| **LR schedule** | Cosine decay |
| **Gradient clip norm** | 1.0 |
| **Early stopping metric** | Macro-$F_1$ |
| $\lambda_1$ | 0.8 |
| $\lambda_2$ | 0.12 |

**Supplementary Table 8.** Model hyperparameters.